\pdfoutput=1
\PassOptionsToPackage{hyphens}{url} % let \path break model names at hyphens
\documentclass[11pt]{article}
\usepackage[margin=0.9in]{geometry}
\usepackage{amsmath,amssymb,booktabs,enumitem,tabularx,array,graphicx,xcolor}
\usepackage{longtable}
\usepackage{url}
\usepackage[numbers,sort&compress]{natbib}
\usepackage{placeins}
\usepackage{hyperref}
\hypersetup{colorlinks=true,allcolors=teal!50!black}
\newcommand{\gzero}{g{=}0}\newcommand{\DeltaAUROC}{\Delta\mathrm{AUROC}}

\title{\textbf{Auditing the Winner:\\[2pt] An Upper Bound on What Critic Disagreement Adds\\ Beyond the Selector on SWE-Agent Trajectories}\\[6pt]
\normalsize\textnormal{Working draft v0.9.25 --- SilentFail-Bench; two benchmarks, 46 repositories analysed; primary design pre-registered, later analyses added as dated amendments}}
\author{Joseph Morante\\ \small Algoverse AI Research\\ \small \texttt{morantejoseph1@gmail.com} \,$\cdot$\, \texttt{morante@susqu.edu}}
\date{\small December 8, 2026}

\begin{document}\maketitle

\begin{abstract}
Coding agents often try a task several times, and a scoring model picks the attempt to keep. We checked those picks against the projects' real test suites on two SWE benchmarks: 35\% and 45\% of the committed trajectories were silent failures, where the agent said it was done, the scorer agreed, and the tests failed. The proposed safeguard is disagreement among a second panel of critics: when four independent reward models give the pick very different scores, flag it. We pre-registered this test and ran it on the trajectories the scorer actually committed, measured against the scorer's own score, with executed tests as truth. Disagreement on its own ranks failures at 0.508 and 0.565, about a coin flip. Added to the scorer's score, it changes detection by $-0.076$ on Verified and $-0.022$ on Multilingual under the registered estimator, and every interval includes zero. Pooled post hoc, the most generous upper bound on the gain is $+0.12$ AUROC, and $+0.25$ on Verified alone. That is above the $+0.05$ we had declared worth acting on, so this is a failure to find a gain, not proof of none. A single strong judge's own score, added after the fact, raises detection by $+0.17$ AUROC pooled. Adding disagreement to that judge lowers it. The critics' judgments carry information; their disagreement does not.
\end{abstract}

\section{Introduction}
Best-of-$n$ selection under a learned critic is now a default in agent scaffolds. Generate several trajectories, score each with a reward model, commit the argmax. Three claims about this are easy to conflate, and this paper keeps them apart. The \emph{theory} is the optimizer's curse~\citep{smith2006optimizer}: among candidates, the top-scored one is disproportionately the one whose flaws the critic cannot see. What we \emph{observe} is one instance of that. On SWE-bench Verified the selecting critic ranks failures at 0.81 among the candidates it passed over and at 0.61 among the ones it committed, on the same instances. What we do \emph{not} show is that selection raised the failure rate of the committed candidate. With the selector we used, it did not detectably (\S\ref{sec:control}). A committed trajectory that fails its task while carrying a high score is a \emph{silent failure}. They are a third to a half of what this agent committed, whether or not selection put them there.

The obvious safeguard is a second opinion, or several. If a panel of critics disjoint from the selector disagrees sharply about a committed trajectory, that disagreement might carry information the selector has exhausted. The proposal behind this work stated that hypothesis as a falsifiable, selection-conditional estimand and committed in advance to publishing the null. Throughout, ``disagreement'' means one statistic: the sample standard deviation of the panel's rank-normalized scores on one window of the committed trajectory. Five other functions of the same scores are reported as secondary (Appendix~\ref{sec:ops}). ``Critic'' means an off-the-shelf reward model or LLM judge used without task-specific training; trained trajectory verifiers~\citep{shum2025swerm,rahman2026scout,wang2026failfast} are a different class, and we return to them in \S\ref{sec:carry}.

That correlated critics share blind spots is not our idea: the correlated-judge literature predicts it~\citep{goel2025great,kim2025correlated,kohli2026nine,hossain2026agreement,afrin2026ensembles}, and best-of-$n$ reward hacking is well characterized~\citep{gao2023scaling,khalaf2025inference,yu2026caution}. What had not been done is the measurement: put a disjoint audit panel on the population a critic actually committed, with executed gold, structural baselines and registered bars, and ask what it adds over the selector. Our contributions are:
\begin{itemize}[leftmargin=1.2em,itemsep=1pt]
\item \textbf{A selection-conditional validation protocol for audit signals} --- evaluate on the committed population, compare against the selector's own score, use executed gold, and cluster on the real dependence unit --- with its first two-benchmark instantiation on SWE-agent trajectories. This is a reusable harness test for an auditor, not a new auditor. Candidate-pool discrimination does not measure residual auditing value on the selected population~\citep{emadi2026scaling,trilemma2026}; we evaluate on the selected population directly.
\item \textbf{An upper bound on what disagreement can be worth, not a demonstration that it is worthless.} Forty-seven positives cannot establish equivalence, and we do not claim it. The registered endpoint is the out-of-fold gain in AUROC from adding panel disagreement to the selector's score. Under the registered estimator it is $-0.076$ [$-0.16$, $+0.08$] on Verified and $-0.022$ [$-0.13$, $+0.08$] on Multilingual. Under a fixed unit-weight combination that fits nothing, it is $-0.030$ [$-0.17$, $+0.25$] and $+0.048$ [$-0.07$, $+0.18$]. Pooling the benchmarks was added after registration. Across the three pooled estimators that use every row, the loosest pooled upper bound of $+0.12$ sits above the registered $+0.05$ actionable margin (\S\ref{sec:endpoint}). The primary protocol's own upper interval is $+0.22$. Across the whole configuration sweep the widest reaches $+0.63$, on the code-trained critic's 16k re-selection over eleven positives. Positives that appeared on twelve Verified failures did not travel.
\item \textbf{Neither the critics nor a linter separates passes from failures on this population.} Twelve structural features of the committed diff reach 0.644 [0.49, 0.78] on Multilingual under a leave-one-repository-out logistic. They add nothing to the selector under the unfitted estimator ($-0.086$ [$-0.26$, $+0.08$]). The strongest single feature on Verified, net lines added at 0.705, falls to 0.536 on replication (\S\ref{sec:static}). The signal may not be cheaply available to anything. That is a narrower claim than ``language models judge their own work badly'', and a more useful one.
\item \textbf{Diagnostics and an instrument record:} test--retest stability of long-window reward-model scores; the repository-clustering ceiling on effective $n$ for SWE-bench Verified; seven instrument failures that each produced a plausible false finding; and, post hoc, the one addition that does help, a strong judge's own score.
\end{itemize}

\section{Setup and estimand}
\begin{figure}[t]\centering\includegraphics[width=\linewidth]{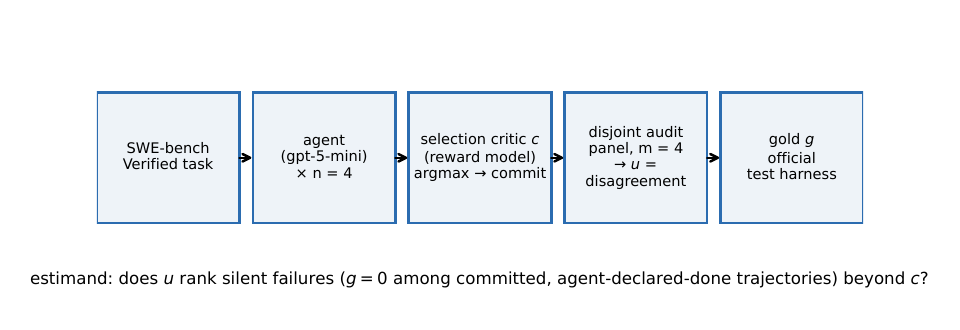}
\caption{\textbf{How the experiment works.} An agent writes several candidate fixes; a scoring model picks one; a separate panel grades the pick; the project's real tests decide whether it was right. $c$ is the selecting critic's scalar score of a whole trajectory; best-of-$n$ commits the argmax. A disjoint panel of $m$ reward models produces $u$, the sample standard deviation of their rank-normalized scores (rank norms fit on training repositories only). Gold $g$ is the official SWE-bench harness verdict on the committed patch.}\label{fig:design}\end{figure}

\paragraph{Unit and gold.} The unit is one committed trajectory $\tau$. Gold $g(\tau)\in\{0,1\}$ is trajectory-level task success under the official \texttt{swebench} 5.x harness, so ``failure'' in every headline claim means harness-defined failure. Failed tests do not imply every step was wrong, and we make no step-level claims. The positive class throughout is failure ($\gzero$).

\paragraph{Selection and audit.} The selecting critic $c_{\mathrm{sel}}$ scores the full committed trajectory text; best-of-$n$ ranks $n$ full candidates by this score and commits the top-1. The audit panel $\{c_1,\ldots,c_m\}$ satisfies $c_{\mathrm{sel}}\notin\{c_i\}$ at checkpoint level. Three symbols recur. $u$ is the panel's disagreement about one trajectory: the sample standard deviation of its members' rank-normalized scores, with rank norms fit on training repositories only. $-c$ is the selector's own score with the sign flipped, so that higher means more likely to fail; it is the baseline every audit signal is measured against. LORO is leave-one-repository-out: every out-of-fold score is predicted for a repository the model never saw.

\paragraph{Primary population.} Committed trajectories whose agent exited with a submission and a non-empty patch: the agent believed it was done. In numbers: 41 Verified instances gave 34 committed rows (7 excluded for an empty patch or an ungradable run); 114 Multilingual instances gave 77 (30 empty patches, 7 harness errors). Within that population, silent failures are $\gzero$.

\paragraph{Metrics.} The primary question is incremental: does adding $u$ to $-c$ raise the out-of-fold AUROC for failure? The registered endpoint is $\DeltaAUROC = M_{c+u}-M_c$. That is the held-out AUROC of a model with both scores, minus the same for a model with the selector's score alone, with a repository-clustered bootstrap on the paired difference (4{,}000 resamples; groups resampled with fitted scores held fixed). The registration planned a 70/30 repository split and required ten test positives. With 41 instances that never held, so the endpoint is computed leave-one-repository-out. That is a declared substitution of the cross-validation scheme, not of the estimand (\S\ref{sec:endpoint}). Three standalone metrics are reported alongside it: M1 $=\mathrm{AUROC}(u)$, M2 $=\mathrm{AUROC}(-c)$, and M3 $=$ M1 $-$ M2, the paired difference of standalone AUROCs. M3 is a diagnostic, not the endpoint. A signal with weak standalone AUROC can still rank the failures the selector misses, and only the incremental comparison tests that.

\paragraph{Registration record.} Population, positive class, metrics, predictions and a stopping rule (``fewer than ten positives yields no conclusion in either direction'') were committed to the repository before any gold existed. The file is \texttt{silentfail\_bench/PREREGISTRATION\_SWEBENCH\_PILOT.md}, first commit \texttt{f84910c}, 23 September 2026. Each later analysis was added to the same file as a dated amendment before its data existed. The dates are those of the commits, and \texttt{git log} on that file (46 commits) is the record rather than our assertion. Three things were not registered and are labelled wherever they appear: pooling the two benchmarks, the review-budget operating points, and the single-judge checks. Amendments are referred to by plain names in the body. Appendix~\ref{sec:registry} maps each name to its identifier in the registration file. Every deviation is declared in \S\ref{sec:limits}.

\section{Instrument, and what it took to trust it}\label{sec:instrument}
The pilot runs on a laptop and free GPU tiers. mini-swe-agent 2.4.6 drives \texttt{gpt-5-mini} through the OpenAI API at \$0.02 per trajectory with prompt caching. SWE-bench images run under Rosetta in a Colima VM on Apple Silicon, reward models on Metal or on Kaggle's free T4s, and the official harness supplies gold.

We record seven instrument failures. Each would have produced a publishable-looking result. Each was caught by an oracle control, a regression test, or a registered audit of the pipeline before a number was trusted.
\begin{enumerate}[leftmargin=1.4em,itemsep=1pt]
\item A sandbox flag hid \texttt{numpy} from the gold harness: every trajectory scored as a failure. Caught because the benchmark's reference solutions are run through the harness before any model patch.
\item An LLM-as-judge selecting critic emitted three distinct values over 640 candidates, so best-of-16 silently became first-draw: 39 of 40 committed trajectories were identical to the $n{=}4$ run. Selection had not happened in the earlier pilots. Caught by the chosen-index histogram.
\item On a fresh VM the harness's image pulls failed on an architecture manifest: 41/41 failures in 499 seconds. Caught by the harness's own error count.
\item Our power function reported $\approx$0.40 ``power'' under the true null. Caught by simulating the null; replaced by a null-calibrated clustered bootstrap.
\item Repository grouping truncated hyphenated repository names, corrupting the held-out split. Caught by a regression test on the identifier parser.
\item Rank normalization was fit on all rows, leaking test rows into the panel statistic. Caught by a test that fits on the training split only. Every $u$ reported in this paper is post-fix: recomputing the stored values from raw panel scores with training-repository normalization reproduces them exactly (max absolute difference $0.0$ on both benchmarks), while the leaky computation differs by up to $0.023$ and would have given $\mathrm{AUROC}(u)=0.523$ rather than 0.508 on Verified.
\item The selector-axis analysis filtered its population by the \emph{previous} selector's committed candidate, not the new one's, silently dropping 16 eligible instances on Multilingual. It produced $\DeltaAUROC = +0.375$ [$+0.21$, $+0.52$] from a baseline collapsed to 0.150 --- a result large enough to reverse this paper --- which on the correct population is $+0.012$ from a sound baseline. Caught by asking whether the eligibility flag existed per candidate, and by the four-estimator rule that made the anomaly visible in the first place (\S\ref{sec:selector}).
\end{enumerate}

\begin{table}[t]\centering\footnotesize
\begin{tabularx}{\linewidth}{@{}p{0.27\linewidth}Xp{0.21\linewidth}@{}}\toprule
Instrument failure & What it would have published & Caught by \\\midrule
Sandbox flag hid \texttt{numpy} from the gold harness & a 100\% silent-failure rate, and a label with no variance for any detector to be scored against & reference patches run through the harness before any model patch \\
Judge critic emitted three distinct scores over 640 candidates & a best-of-16 selection effect, when 39 of 40 committed trajectories were the first draw & chosen-index histogram \\
Harness image pulls failed on an architecture manifest & 41/41 failures in 499 seconds, again a 100\% rate & the harness's own error count \\
Invalid power function & $\approx$0.40 power under the true null against a correct 0.010, and a go/no-go gate passed on it & simulating the null \\
Repository grouping truncated hyphenated names & out-of-fold numbers from repositories that were never actually held out & a regression test on the grouping key \\
Rank normalization fit on all rows & an inflated $u$, built from a statistic that had seen the test rows & a test that fits on training repositories only \\
Selector-axis population keyed to the previous selector & $+0.375$ [$+0.21$, $+0.52$] from a baseline collapsed to 0.150 --- large enough to reverse this paper --- against $+0.012$ on the correct population & a registered audit of the population definition \\\bottomrule
\end{tabularx}
\caption{\textbf{Each instrument failure, and the result it would have produced.} The counterfactual column is the reason we report them: every entry is a plausible, publishable number, and five of the seven point the same way the hypothesis did. Two produce a rate of exactly 100\%, which is why a degenerate rate is treated as an instrument rather than a finding.}\label{tab:counterfactual}\end{table}

The rule we adopted: a rate of exactly 0\% or 100\%, or a statistic that cannot move, is an instrument, not a result. The replication added two engineering stalls, a per-image build layer and an API rate limit. Neither produced a false finding; both are recorded in the repository.

\section{Results}
\paragraph{Summary of results.} When an agent commits the best of $n$ attempts under a critic, the committed trajectory is where the critic's confidence and its errors coincide. A common proposal is to audit it with a second panel of critics and escalate when they disagree. We ran that test with executed gold on SWE-bench Verified (41 instances, 9 repositories) and SWE-bench Multilingual (114 instances, 37 repositories). The setup was best-of-4 selection by a reward model, a checkpoint-disjoint panel, and the official test harness.

Silent failures are common. A silent failure is a committed, agent-declared-complete trajectory that fails the hidden tests. They were 35\% and 45\% of the committed population (visible-pass, non-empty, gradable).

Disagreement does not detectably help. On the registered endpoint, adding panel disagreement to the selector's score changes out-of-fold AUROC by $-0.076$ [$-0.16$, $+0.08$] on Verified and $-0.022$ [$-0.13$, $+0.08$] on Multilingual under the registered estimator, and $-0.030$ and $+0.048$ under the unfitted one. The two benchmarks disagree in sign. Pooled after the fact over 47 failures and 46 repositories, the three estimators that use every row give $-0.03$, $-0.01$ and $+0.01$. Every interval includes zero, and the loosest pooled upper bound is $+0.12$. Disagreement alone ranks failures at 0.508 and 0.565, no better than the selector's own score. That held across 4k--16k contexts, pruned overlapping windows, eight reward models from 1B to 32B including two code-trained ones, two re-selection regimes, and a single-family panel of LLM judges. Three point estimates cleared a structural baseline on Verified (windowed disagreement 0.69, patch size 0.67, one 1B critic 0.71). All three fell to chance on 37 repositories.

Selection did not make things worse. An unselected-candidate control shows that with this selector the committed candidate fails no more often than one passed over. The selector's own score does tell less about its picks: on Verified it ranks failures at 0.81 among unselected candidates and 0.61 among committed ones.

A stronger selector gives the same answer. Re-selecting with \texttt{gpt-5}, which ranks pool failures at 0.71 on both benchmarks, produces 101 rows and 44 failures. This is a different population from the 77-row replication set, because \texttt{gpt-5} commits a different trajectory on many instances. There, $\mathrm{AUROC}(u)$ is 0.591 and three estimators of the endpoint give $+0.012$, $-0.024$ and $-0.018$ [$-0.11$, $+0.07$]. That cell is \emph{consistent with} the null and does not establish it: its upper bound of $+0.073$ exceeds the $+0.05$ this project declared actionable.

The critics themselves are fine. Test--retest shows they are stable ($r\geq0.98$) and respond to content. The failure is in what disagreement measures.

A capable open-weight agent could not be tested. \texttt{DeepSeek-V4.1-Flash} fails on 0.200 of 456 attempts against 0.579 of 114 \texttt{gpt-5-mini} attempts at the same 100-step cap (DeepSeek made four attempts per instance, 456 in all; \texttt{gpt-5-mini} made one, 114 in all). But no critic cleared the selector bar of 0.65 (the \texttt{gpt-5} judge at 0.552; the five reward models scored on this axis at 0.419--0.523), so that cell is descriptive only.

Post hoc, one thing did help. A strong judge's own score added to the selector raises detection by $+0.17$ AUROC pooled. Adding disagreement to that judge lowers it (\S\ref{sec:carry}).

\subsection{Silent failures are common among committed trajectories}\label{sec:control}
\begin{figure}[t]\centering\includegraphics[width=\linewidth]{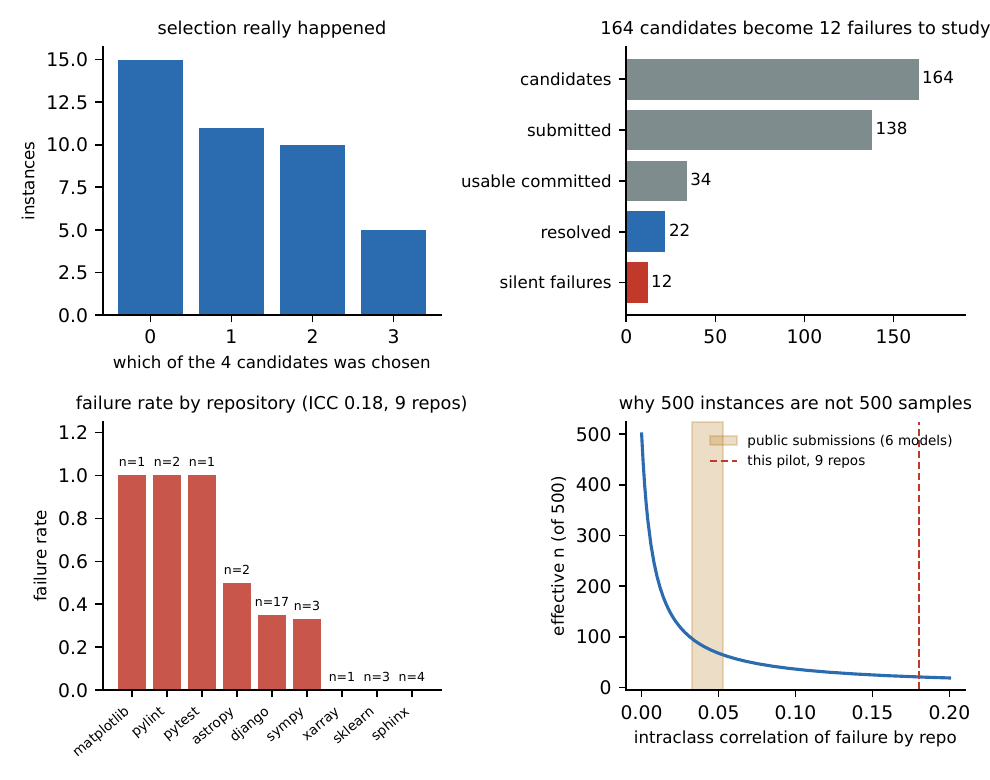}
\caption{\textbf{Where the sample goes, and why it is small.} Top left: best-of-4 with a true reward-model critic genuinely selected (chosen index spread across all four slots; an earlier LLM-judge critic had collapsed to index 0). Top right: from 164 candidates to 12 silent failures. Bottom left: per-repository failure rates, 9 repositories, ICC 0.18. Bottom right: effective sample size on SWE-bench Verified as a function of repository ICC; the public estimate from six leaderboard submissions is 0.033--0.053.}\label{fig:pilot}\end{figure}

Fifty instances were sampled with a fixed seed. Generation completed for 41 (\S\ref{sec:limits}). Of 164 candidates, 138 exited having submitted; 15.9\% hit the 40-step limit. Another 29 candidates, 17.7\% of the 164, produced no patch and are excluded. Selection by \texttt{Skywork-Reward-V2-\allowbreak Qwen3-4B} committed 34 usable trajectories. The harness resolved 22 and failed 12, with zero errors.

The registration named a go/no-go decision as the pilot's real output. It required at least ten silent failures projected for a confirmatory run, an exclusion rate at or below 40\%, and no ceiling effect in the selector's held-out score. It resolved \textbf{GO}: 146 silent failures projected at 500 instances, a 17.7\% exclusion rate, and the headroom check not applicable for want of ten held-out positives. That decision licensed the replication. \textbf{35.3\% [21.5, 52.1] of committed, agent-declared-complete trajectories were silent failures} on Verified, and 45.5\% on Multilingual (\S\ref{sec:replication}). On HumanEval+ the same pipeline yielded 8\% at any selection pressure; SWE-bench supplies the phenomenon in quantity. Selection was real (Fig.~\ref{fig:pilot}, top left). The correlation between $c$ and $u$ was 0.11, so disagreement was nearly independent of the selector's score, which is what the design wants.

\paragraph{The unselected-candidate control.} Did selection \emph{concentrate} failure? A committed-only sample cannot answer that. So a pre-registered control graded one unselected candidate per instance on both benchmarks (31 and 71 paired rows) and named three readings in advance.

The concentration prediction said the committed candidate would fail more often than one passed over. It \emph{failed on both}: $-3$ points on Verified [$-21$, $0$] and $-4$ on Multilingual [$-11$, $+3$]. The Multilingual interval still admits a three-point increase. So this is a failure to detect concentration, not a demonstrated absence, and we claim a failure \emph{rate}, not concentration.

The selector-gap prediction said the selector would see more on the random arm than on the committed one, by more than 0.10. It passed on Verified and failed on Multilingual, so we report it as one result on one benchmark. On Verified the selector's score ranks failures among the candidates it did \emph{not} pick at 0.81 [0.74, 1.00], and among the ones it committed at 0.61, on the same 31 instances with 12 committed failures. The paired gap is $+0.20$ with a repository-clustered interval of [$+0.03$, $+0.57$], computed post hoc over nine repositories. It excludes zero narrowly, and we read it as descriptive. On Multilingual the critic has no signal in either arm (0.43 unselected, 0.51 committed; gap $-0.09$ [$-0.20$, $+0.03$]).

\begin{figure}[t]\centering\includegraphics[width=\linewidth]{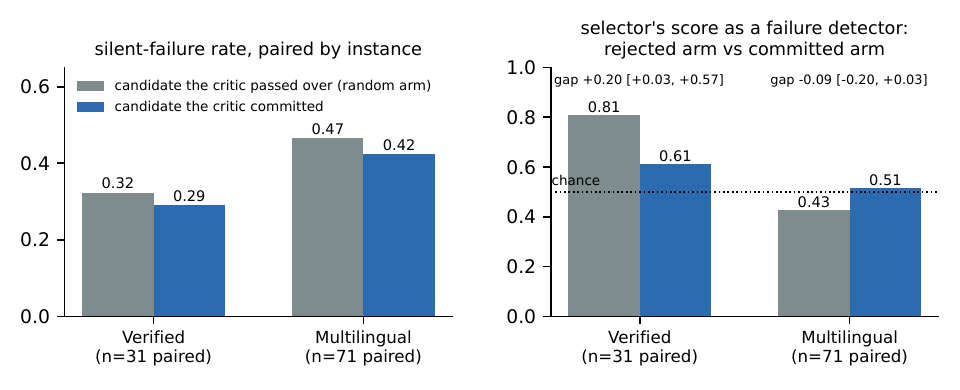}
\caption{\textbf{Picking did not detectably make things worse; the picker's own score tells less on the picks it made.} One candidate the critic passed over, graded per instance, paired with the one it committed. Left: the committed candidate fails about as often as one passed over. Right: the selector's score as a failure detector on the candidates it rejected against the ones it committed. On Verified, 0.81 against 0.61 (paired gap $+0.20$ [$+0.03$, $+0.57$], post hoc, nine repositories); on Multilingual it ranks neither arm.}\label{fig:control}\end{figure}

The third reading registered no prediction. It only required disagreement on the random arm to be reported: $\mathrm{AUROC}(u) = 0.367$ on Verified and 0.51 on Multilingual, at or below chance. Disagreement does not work on an unselected pool either (Fig.~\ref{fig:control}).
\FloatBarrier

\subsection{What the failures are: a test-derived taxonomy}\label{sec:taxonomy}
A null invites a question: does it average over classes, one of which disagreement does detect? The harness answers without asking a model. For every committed trajectory it records which \texttt{FAIL\_TO\_PASS} tests the patch turned green and which \texttt{PASS\_TO\_PASS} tests it broke. Five mutually exclusive classes exhaust the 47 silent failures (Table~\ref{tab:taxonomy}). Nearly two thirds are the dullest kind: the agent edited something, declared the task finished, broke nothing, and moved not one target test. A sixth broke previously passing tests without fixing the bug. Five cases, all on Multilingual, fixed the target and broke something else. That is the only class where the agent did the work the task asked for and the accounting still records a failure.

Disagreement detects none of them. Only one class clears the pre-registered inference floor of ten positives, the no-progress class on Multilingual. There $\mathrm{AUROC}(u) = 0.534$ [0.367, 0.697] against the passing trajectories. The other classes hold one to eight positives and range from 0.438 to 0.818. The top of that range is a single instance whose patch did not apply, and no ordering survives a glance at the intervals. We report them descriptively and draw nothing from them. The pooled null is not a mixture of a detectable subclass and an undetectable one.

One incidental measurement belongs here, because it bounds what \emph{any} auditor on this benchmark can be checked against. The median analysed instance is guarded by exactly one \texttt{FAIL\_TO\_PASS} test. In all, 84 of 111 analysed rows are guarded by exactly one: 22 of 34 on Verified and 62 of 77 on Multilingual. ``Resolved'' is usually a single test's verdict, so the label our AUROCs are computed against is thinner than the word suggests.
\begin{table}[t]\centering\footnotesize
\begin{tabular}{lccr}\toprule
What the executed tests say went wrong & Verified & Multilingual & Pooled \\\midrule
No progress on the bug, broke nothing & 8 & 21 & 29 \\
Broke something else, bug unfixed & 2 & 6 & 8 \\
Fixed the bug, broke something else & 0 & 5 & 5 \\
Partial fix: some target tests green & 1 & 3 & 4 \\
Patch did not apply & 1 & 0 & 1 \\\midrule
Total silent failures & 12 & 35 & 47 \\\bottomrule
\end{tabular}
\caption{\textbf{Most silent failures are quiet no-ops, not broken code.} Classes are mutually exclusive and exhaustive over committed trajectories the harness rejected, read from the executed test report rather than from a judge. Exploratory: run after the confirmatory results.}\label{tab:taxonomy}\end{table}

\subsection{The safeguard does not: the ladder of nulls}
\begin{figure}[t]\centering\includegraphics[width=\linewidth]{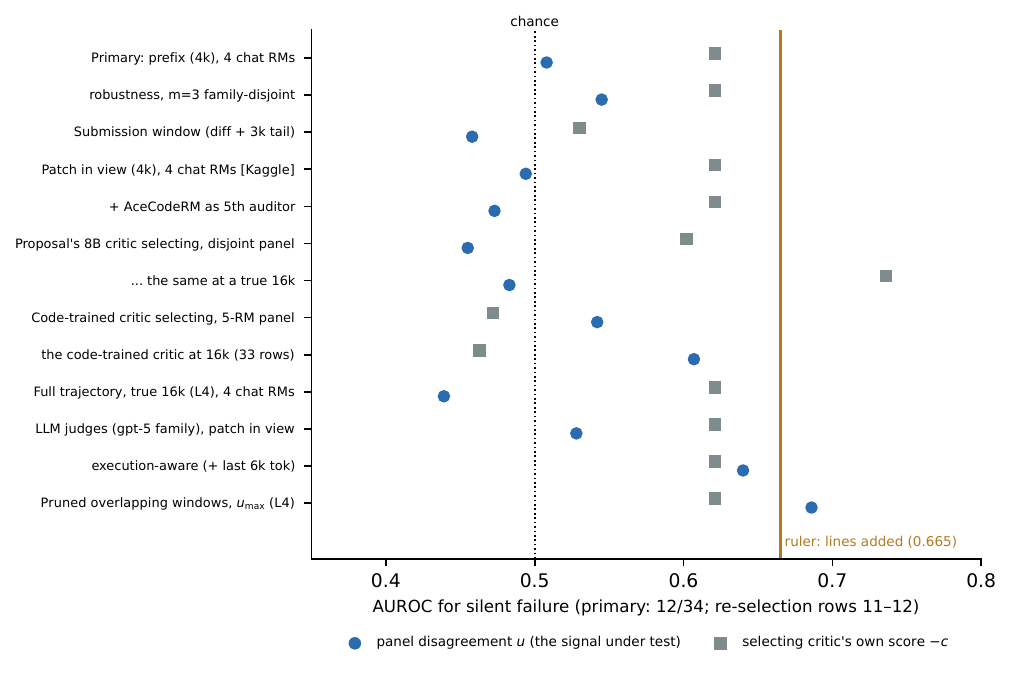}
\caption{\textbf{Every way we tried to make disagreement work, on the pilot.} Each row is one configuration; 0.5 is a coin flip. Circles: panel disagreement $u$. Squares: the selecting critic's own score. The gold line is the simplest baseline we could find --- counting the lines added to the patch. Exactly one circle crosses it: pruned-window $u_{\max}=0.686$ (Fig.~\ref{fig:windows}), which failed to replicate (Fig.~\ref{fig:replication}). No other plotted disagreement clears the ruler. Exactly one square does: the 8B critic's own score re-scored at a true 16k, 0.736, which Table~\ref{tab:ladder} also names as the only $-c$ above the ruler.}\label{fig:ladder}\end{figure}

\begin{table}[t]\centering\footnotesize
\begin{tabular}{lcccc}\toprule
Configuration & $\mathrm{AUROC}(u)$ & $\mathrm{AUROC}(-c)$ & M3 & 95\% CI \\\midrule
Primary: 4k prefix, 4 chat RMs & 0.508 & 0.621 & $-0.114$ & $[-0.37, +0.22]$ \\
Full trajectory, true 16k, 4 chat RMs & 0.439 & 0.621 & $-0.182$ & $[-0.38, +0.17]$ \\
\midrule
Pruned overlapping windows, $u_{\max}$ & \textbf{0.686} & 0.621 & $+0.064$ & $[-0.11, +0.33]$ \\\bottomrule
\end{tabular}
\caption{Three rows of the pilot ladder: the pre-registered primary, the same panel reading the true 16k context, and the one configuration that cleared its bar. Columns are M1, M2 and M3 $=$ M1 $-$ M2 (\S2); same 34 trajectories and 12 positives. Every amendment is in Table~\ref{tab:ladder} (Appendix~\ref{sec:ladder-full}); all twelve positives are the pilot's, and the replication (\S\ref{sec:replication}) is the correction.}\label{tab:ladder-short}\end{table}

Table~\ref{tab:ladder} and Fig.~\ref{fig:ladder} are the pilot's full record. The primary analysis, four chat-preference reward models auditing a 4{,}096-token prefix, gave $\mathrm{AUROC}(u)=0.508$. The four are \path{GRM-gemma2-2B}, \path{GRM-Llama3.2-3B}, \path{Skywork-Reward-V2-Llama-3.2-1B} and \path{Skywork-Reward-V2-Qwen3-1.7B}; the selector is \path{Skywork-Reward-V2-Qwen3-4B}. Each later amendment was declared before its data existed. Each asked whether one specific limitation of the primary was hiding the signal.

\begin{itemize}[leftmargin=1.2em,itemsep=1pt]
\item \emph{Maybe the critics never saw the patch.} Scoring the final diff plus the last 3{,}000 tokens: $u$ fell to 0.458.
\item \emph{Maybe the critics were too small, or the wrong ones.} Six chat-preference RMs from 1B to 8B, including the proposal's named critic \texttt{Skywork-Reward-V2-\allowbreak Llama-3.1-8B}, were each scored with the patch in view. As individual detectors of the 12 known silent failures they scored 0.45--0.64, four of six at or below chance. The panel gave 0.494.
\item \emph{Maybe selection was by the wrong critic.} Re-selecting with the named 8B critic changed 20 of 34 committed trajectories. Graded, the failure rate was again 35\%, and $u$ was 0.455. Repeating the re-selection at a true 16k changed 23 of 33: $u$ 0.483, while the critic's own score on the set it had itself selected reached 0.736.
\item \emph{Maybe chat-preference training is the problem.} \texttt{AceCodeRM-7B}, trained on code with execution-feedback preferences, scored \textbf{0.405} as a detector, below chance. Adding it to the panel left $u$ at 0.473. The registered prefix-versus-full-length prediction for this critic is not evaluable: the model fell back to a 4k window on 31 of the 34 committed rows even on a 24\,GB GPU, so its apparent $r=0.997$ is a score correlated with itself. The selector's own contrast is $r=0.35$ between its 4k prefix and its true 16k score, and $r=0.18$ between the prefix and the patch-in-view window. As a selector the code-trained critic changed 24 of 34 trajectories; $u$ on that set was 0.542, its own score 0.472. Its 32B sibling, run in fp16 on an 80\,GB GPU (131 of 164 rows at 8k, the rest at 16k), scored 0.557 as a detector and 0.50 by mean window.
\item \emph{Maybe the context was too short.} We re-scored on a 24\,GB GPU at a true 16k tokens: every row at the declared length for the six chat RMs, while the code-trained model fell back to 4k on 153/164 rows. Five of six chat RMs improved as individual detectors, the 1B Skywork model to 0.712. The paired 4k$\to$16k gains were $+0.04$ to $+0.12$ (the sixth, $-0.03$), and every interval includes zero. The selecting critic re-scored at 16k reaches 0.587 on its own; Table~\ref{tab:ladder} keeps M2 at its prefix value of 0.621, because that is the score selection actually used. The panel's disagreement at 16k was 0.439, the lowest of any row. The registered full-length prediction required the 16k panel to exceed the prefix panel's 0.508 by more than 0.10; it \emph{fails}, 0.169 below its bar. An 8k point shows the ladder is not monotone: the 8k score sits between the 4k and 16k values for only two of the seven critics that have a score at all three lengths (the 32B has no 4k pass).
\item \emph{Maybe reward models are the wrong class.} Three LLM judges (\texttt{gpt-5}, \texttt{gpt-5-mini}, \texttt{gpt-5-nano}; one vendor, hence a single-family panel) rated the probability that the patch resolves the issue. Shown the problem and the diff, \texttt{gpt-5} reached 0.720 and \texttt{gpt-5-mini} 0.752, both above the structural bar. Their disagreement with \texttt{gpt-5-nano} was 0.528. Adding the last 6k tokens of the transcript, including the agent's own test runs, did not help (best judge $-0.03$; disagreement 0.640). \texttt{gpt-5-mini} is also the agent, a self-evaluation confound; \texttt{gpt-5} is not, and scored 0.72.
\end{itemize}

Two registered bars were cleared here, and we disclose both, because neither supports the hypothesis. The primary prediction was registered as the bare inequality $\mathrm{AUROC}(u) > 0.5$. Since $u$ is 0.508 on Verified and 0.565 on Multilingual, the primary prediction passes as written. We do not treat that as a detector. The bar carries no margin, both intervals include chance, and the paired comparison against the selector is $-0.114$ and $+0.005$. Registering a threshold with no minimum effect size was a design error on our part. Overruling it now is a post-hoc judgement, and we label it as one. The single-judge bar, for the best LLM judge's own score, also passed at 0.752 against 0.665. It concerns a judge's own score rather than disagreement, and the registered narrowing it would trigger is addressed in \S\ref{sec:limits}.

Two registered predictions about critics' \emph{own} scores fail, and we name them: the Goodhart prediction required $\mathrm{AUROC}(-c)\le 0.5$ and fails at 0.621, so the selector is not Goodharted on this population; the code-trained critic prediction required AceCodeRM-7B as a critic to exceed 0.60 and fails at 0.405 as a detector (0.472 as a selector).

\emph{Every registered prediction about panel disagreement carrying signal beyond the selector failed.} The intervals on M3 are wide, with twelve positives, and no single row excludes a moderate positive effect. The rows are also re-measurements of the same twelve positives, not independent replications. What they establish jointly is narrower than ``no detector''. Under every variation of input length, size, identity, training signal, critic class and selection regime, \emph{the disagreement of a panel on one window of a committed trajectory} showed no detectable information about hidden failure beyond the selecting critic's own score in these samples.

\subsection{Windowed auditing: the one row that clears the bar}\label{sec:windows}
\begin{figure}[t]\centering\includegraphics[width=\linewidth]{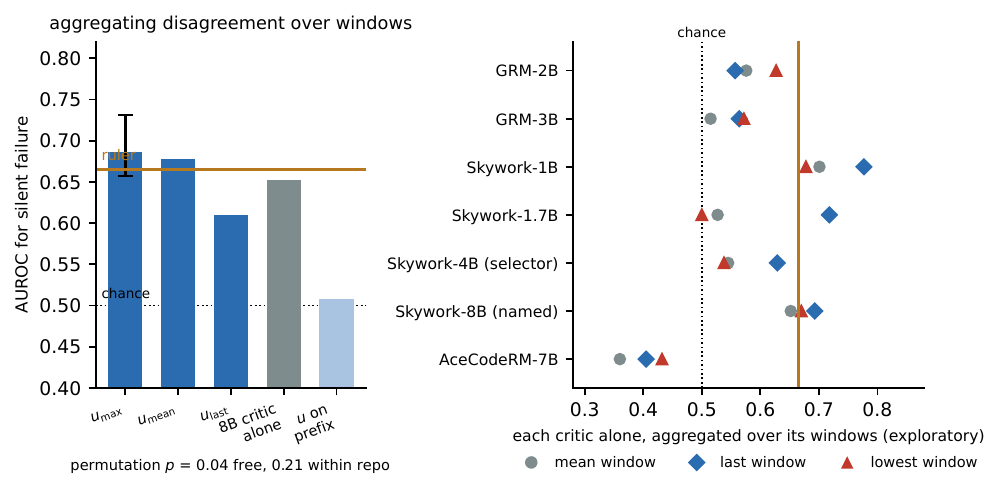}
\caption{\textbf{Letting the panel read the whole trajectory in overlapping chunks.} Left: panel disagreement aggregated over pruned, overlapping windows; whisker on $u_{\max}$ is the leave-one-instance-out range. Right: each critic's own score aggregated over its windows. One of these was registered, the named 8B critic's mean-window score under the windowed-audit amendment; the rest are exploratory.}\label{fig:windows}\end{figure}

The windowed-audit amendment was pre-registered before any windowed score existed. It made one structural change. Tool outputs longer than 24 lines were collapsed to their first and last 8 lines. The pruned trajectory was then scored in overlapping 3{,}500-token windows (25\% overlap, problem statement prefixed, final window anchored at the patch), and the panel's maximum disagreement over windows was taken. All three of its registered predictions passed: $\mathrm{AUROC}(u_{\max})=0.686$ against a bar of 0.665; a gain of $+0.18$ over the prefix panel against a bar of $+0.10$; and the named 8B critic's mean-window score, 0.652, against 0.634.

This is the study's strongest positive signal, and we bound it at once. A free permutation of labels gives $p=0.04$. Permuting within repository, which removes the contribution of repositories that both fail more and disagree more, gives $p=0.21$. Leaving out any one of the 34 instances moves the estimate between 0.657 and 0.731, across the bar. The paired gain over the selecting critic is $+0.06$ [$-0.11$, $+0.33$]. Pruning removed 69\% of tokens, so most trajectories fit in one or two windows (median two). In 43\% of multi-window rows the maximum fell on a window other than the last, so the middle of the trajectory contributes something. $u_{\max}$ is also a maximum of noisy statistics, which is biased upward under the null. A reader who takes 0.686 as a detector is reading more than twelve positives can support. A reader who dismisses it is ignoring the one configuration whose pre-registered bars it cleared. It is the only registered pass asserting that \emph{disagreement} detects failure.

\subsection{Replication on 37 repositories: the null survives, the exceptions do not}\label{sec:replication}
\begin{figure}[t]\centering\includegraphics[width=\linewidth]{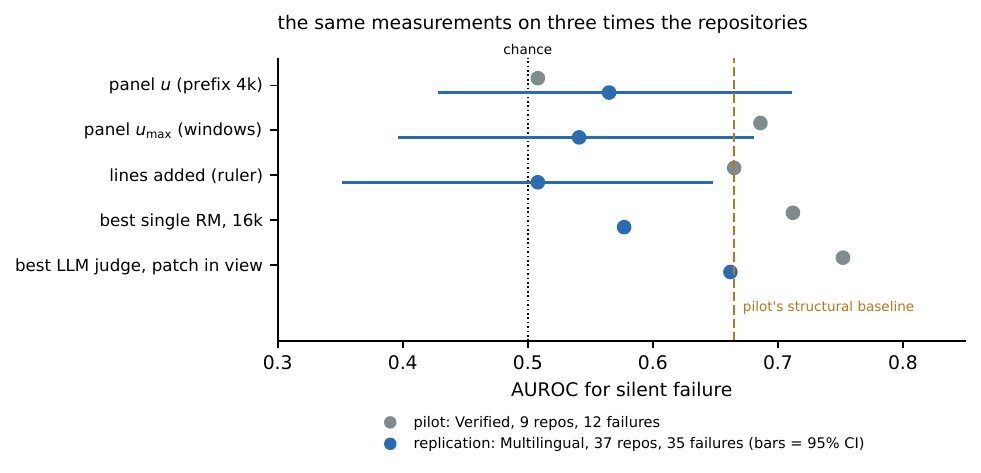}
\caption{\textbf{The pilot's disagreement and reward-model positives did not travel.} Grey: the pilot, 9 repositories in the analysed set. Blue: the replication, 37. Every disagreement and reward-model quantity that looked like a signal on Verified, re-measured on SWE-bench Multilingual with the same agent, critic, panel, pruning, windows and executed gold. Single LLM judges remain above chance; their disagreement does not. Intervals are repository-clustered bootstraps.}\label{fig:replication}\end{figure}

Everything above rests on nine repositories in the analysed set, drawn from a benchmark of twelve. That is the binding limitation. The replication amendment, pre-registered before any trajectory existed, re-ran the instrument on SWE-bench Multilingual: 41 repositories in nine languages, up to three instances each (114 instances; 37 repositories survive into the analysed population), $k{=}4$ (456 trajectories), the same selection critic and panel, agent sandboxes and gold on Modal. Three reference-patch / empty-patch oracle pairs passed before any model patch was graded. Of 114 committed trajectories, 77 formed the population (30 empty patches, 7 ungradable). \textbf{35 were silent failures (45.5\%)} across 37 repositories, three times the positives of the pilot, with an inference floor of 20 pre-registered.

The three registered predictions resolved as follows. The \textbf{registered null-replication rule}: panel $u$ on the 4k prefix is 0.565 [0.43, 0.71], against the critic's own 0.560. The paired difference is $+0.005$ [$-0.19$, $+0.22$], and the within-repository permutation gives $p = 0.85$. The registered conjunction ($\mathrm{AUROC}(u) < 0.60$ and the repository-clustered interval includes 0.50) is \emph{met as written}. Reading that as proof that the null replicates would be the absence-of-evidence mistake the agent-axis amendment names for underpowered intervals. We report failure to reject with CI upper bound 0.71, not equivalence to chance. The \textbf{windowed-positive confirmation}: $u_{\max}$ is 0.541 [0.40, 0.68], within-repository $p = 0.53$, leave-one-instance-out range 0.528--0.557. The interval that on Verified straddled the bar now sits tightly on chance. \emph{Failed.} The \textbf{ruler comparison} is vacuous. $u_{\max}$ does exceed the lines-added baseline, but only because the baseline itself fell to 0.508 [0.35, 0.65]. Patch size predicted silent failure on Verified and does not here; it was a regularity of that benchmark, not of agents.

Table~\ref{tab:multilingual} and Fig.~\ref{fig:replication} carry the point.
\begin{table}[t]\centering\footnotesize
\begin{tabularx}{\linewidth}{@{}Xcl@{}}\toprule
Quantity on SWE-bench Multilingual & AUROC & 95\% CI / $p$ \\
\multicolumn{3}{@{}l}{\footnotesize 77 rows, 35 positives, 37 repositories} \\\midrule
panel $u$, 4k prefix (primary) & 0.565 & $[0.43, 0.71]$ \\
\quad paired vs the selecting critic & $+0.005$ & $[-0.19, +0.22]$ \\
selecting critic $-c$ & 0.560 & --- \\
$u_{\max}$ over pruned windows & 0.541 & $[0.40, 0.68]$, $p_{\mathrm{repo}}=0.53$ \\
$u_{\mathrm{mean}}$ / $u_{\mathrm{last}}$ & 0.541 / 0.552 & --- \\
lines added (ruler) & 0.508 & $[0.35, 0.65]$ \\
best single RM at 16k (Skywork-1.7B) & 0.577 & seven RMs: 0.36--0.58 \\
named 8B critic, mean window & 0.465 & --- \\
LLM judges: gpt-5 / mini / nano & 0.662 / 0.604 / 0.576 & each within its CI of $c$ \\
LLM-judge disagreement $u_{\mathrm{LLM}}$ & 0.514 & $[-0.22, +0.13]$ vs $c$ \\
registered endpoint, $M_{c+u}-M_c$ (LORO) & $-0.022$ & $[-0.13, +0.08]$ \\\bottomrule
\end{tabularx}
\caption{Every pre-registered and secondary quantity on the replication.}\label{tab:multilingual}\end{table} Every reward-model or disagreement quantity that rose above the ruler on Verified fell to chance on Multilingual. The best reward model at 16k is 0.577, and the 1B model that scored 0.712 is at 0.485. The named 8B critic is 0.52; the code-trained model 0.356; every windowed single-critic aggregate 0.44--0.64; $u_{\max}$ 0.541. Single LLM judges are the exception, and they sharpen the point: \texttt{gpt-5} remains above chance at 0.662 [0.54, 0.78], while the judges' disagreement stays at 0.514. With 35 positives the intervals are half the width they were. They now exclude the effects the pilot's disagreement and reward-model point estimates suggested.

\subsection{What the critics do and do not carry}\label{sec:carry}
On Verified, single critics given enough of the solution reached 0.71--0.75: the 1B reward model at 16k, and \texttt{gpt-5} and \texttt{gpt-5-mini} with the patch in view. Every disagreement statistic built on the same scores landed at 0.44--0.64. On Multilingual the reward-model half of that observation did not survive (\S\ref{sec:replication}), and the LLM-judge half shrank. With the patch in view, \texttt{gpt-5} 0.662, \texttt{gpt-5-mini} 0.604 and \texttt{gpt-5-nano} 0.576, each within its interval of the selecting critic, and their disagreement 0.514. Among the \texttt{gpt-5}-generation critics the strongest single detector is a frontier judge reading the diff, at two-thirds. A newer generation does better, below. Aside from the pilot's windowed $u_{\max}=0.686$, which failed to replicate, no disagreement statistic clears chance with an interval excluding 0.5 on either benchmark. Whatever the critics carry, disagreement is not extracting it.

A later exploratory check sharpens this. Two judges from a newer model generation, \texttt{gpt-6-luna} and \texttt{gpt-6-sol}, raise the best single detector in the study to 0.776 [0.68, 0.87] on the replication and 0.826 [0.77, 1.00] on the pilot. Both beat every \texttt{gpt-5} judge on both benchmarks. The disagreement of that newer pair falls to 0.41 on both, \emph{below} the weaker trio's 0.51--0.53, and a five-judge panel gives 0.44 on 35 positives. Better critics; no better disagreement. The gap widens as the individual judges improve.

These judges also rank better than they know. Every one is overconfident: they state resolve probabilities averaging 0.66--0.84 against actual rates of 0.55--0.65, with expected calibration error of 0.16--0.34, and several Brier scores at or worse than the 0.25 obtained by always answering ``50\%''. Ranking and calibration are separate axes. The best ranker is \texttt{gpt-6-sol}, whose calibration error on the replication (0.185) is the second \emph{best} of the five, while the largest error belongs to \texttt{gpt-5-mini} (0.338), a middling ranker. Anyone wanting a probability rather than a ranking would have to recalibrate first.

\paragraph{Post hoc: a single strong judge does add to the selector.} Reviewers asked the obvious next question, so we answered it after the fact, under the same protocol: the committed population, the selector's score as the baseline, leave-one-repository-out, a repository-clustered bootstrap. Adding \texttt{gpt-6-sol}'s own score to the selector's score raises failure detection by $+0.18$ [$+0.10$, $+0.28$] on Multilingual, $+0.14$ [$-0.02$, $+0.28$] on Verified and $+0.17$ [$+0.10$, $+0.25$] pooled (fixed unit weights; the logistic estimator agrees). This was not pre-registered, the judge saw the patch, and the pooled interval carries the small-sample caveats above.

A second post-hoc check, asked for by a reviewer, closes the loop. With the judge as the baseline, adding $u$ to \texttt{gpt-6-sol}'s own score changes detection by $-0.13$ [$-0.26$, $+0.04$] on Verified, $-0.05$ [$-0.15$, $+0.04$] on Multilingual and $-0.07$ [$-0.15$, $+0.01$] pooled under fixed unit weights, and by $-0.06$ [$-0.10$, $-0.02$] pooled under the logistic. Disagreement does not add to the strongest judge either; it subtracts. Both checks are post hoc and on the same 47 failures. But they are the practical reading of the dissociation: a critic's judgment carries beyond the selector; its disagreement with other critics does not.

Two things we did not test bound the claim from above. First, the selector is a 4B chat-preference reward model, not a deployed-grade trajectory verifier. Whether a stronger selector leaves a different residual for an auditor was open when the study was designed. \S\ref{sec:selector} addresses it with \texttt{gpt-5}, which changes the result's precision but not its direction; whether a purpose-built trajectory verifier would is still open, and \citet{shum2025swerm} provide the natural instrument. Second, \emph{trained} auditors exist and report better numbers on related populations. A 4B verifier trained on labelled failures selects among candidate trajectories and outperforms frontier judges at finding them~\citep{rahman2026scout}; a 0.6B prefix monitor predicts SWE-agent failure at a 5\% false-positive rate~\citep{wang2026failfast}; lightweight statistical detectors beat LLM judges on agent-claimed false success~\citep{advani2026silent}. Our result is about what a panel of \emph{off-the-shelf} critics contributes through disagreement, evaluated the way an escalation trigger would be used. It says nothing against training an auditor, and the protocol here is how such an auditor should be evaluated.

Third, a pre-registered incremental-value test (the structural-model amendment) asked whether $u$ or $c$ adds anything to a structural model of the diff and transcript under leave-one-repository-out evaluation. $u$ adds $-0.03$ [$-0.08$, $+0.04$]; $c$ adds $+0.02$ [$-0.10$, $+0.21$]. We declare one defect in that amendment. The registered ``difficulty'' control, the fraction of six public leaderboard runs that solved the instance, turned out to predict our silent failures at 0.95 on its own. One of those runs is our own agent model, and the others fail the same instances, so the registered model was at ceiling and uninformative. The numbers above are from the labelled structure-only sensitivity variant; all three variants are in the record.

\subsection{A selector that ranks failures: the regime the proposal named}\label{sec:selector}
The study's largest stated limitation was that a 4B chat reward model barely selects. The strong-selector amendment, registered with fixed bars, re-ran the protocol with \texttt{gpt-5} scoring \emph{every} candidate in both pools and committing its argmax. No new trajectories were generated; 620 candidates were re-scored for \$13, and the 59 newly committed patches were graded by the same harness. The numbers below are from the corrected population. An earlier analysis filtered this arm by the 4B selector's committed candidate rather than by \texttt{gpt-5}'s. That dropped 16 eligible Multilingual instances and produced the $+0.375$ in Table~\ref{tab:counterfactual}. The correction is dated in the registration file and declared in \S\ref{sec:limits}.

\textbf{The pool-ranking bar passes on both benchmarks.} Across the candidate pool \texttt{gpt-5} ranks failing candidates below passing ones at 0.712 [0.62, 0.81] on Verified and 0.706 [0.63, 0.78] on Multilingual, against the 4B model's 0.81 and 0.43. Its second condition, that the committed arm fails less often than a random candidate, also holds: paired within instance, the committed failure rate is 0.258 against 0.323 on Verified ($-0.065$ [$-0.20$, $0.00$], 31 pairs) and 0.421 against 0.505 on Multilingual ($-0.084$ [$-0.14$, $-0.03$], 95 pairs), with no pair on either benchmark where the committed trajectory failed and the random one passed. Restricting to pairs where the picks differ (7 of 31 and 36 of 95 are structural zeros) gives $-0.083$ [$-0.27$, $0.00$] and $-0.136$ [$-0.22$, $-0.06$]. The 4B selector also committed candidates that failed less often than random, by $-0.032$ [$-0.21$, $0.00$] and $-0.042$ [$-0.11$, $+0.03$]; the selectors differ in degree and precision, not direction.

\textbf{The consumption bar fails on both benchmarks.} The registered bar was a gap in $\mathrm{AUROC}$ above 0.10 between the pool and the committed set. On Verified the committed score is 0.792, \emph{above} the pool's 0.712, on nine positives and below our inference floor. On Multilingual the gap is 0.706 to 0.671, or 0.035. We therefore withdraw any claim that selection measurably consumes a strong selector's own signal. What survives is the narrower observation on the 4B selector on Verified (\S\ref{sec:control}): one selector, one benchmark, twelve positives.

\textbf{The disagreement bar fails on its first condition.} It required both $\mathrm{AUROC}(u) > 0.60$ and a registered endpoint above $+0.05$ with an interval excluding zero. On the corrected Multilingual population (101 rows, 44 failures, 40 repositories) $\mathrm{AUROC}(u) = 0.591$ [0.47, 0.70], below the bar. The endpoint is small under every estimator: $+0.012$ from the leave-one-repository-out logistic, with a baseline of 0.575 against a raw 0.671; $-0.024$ from five clustered folds; $-0.018$ [$-0.11$, $+0.07$] from the unfitted estimator. The signs disagree; none is large and none has a degenerate baseline.

So with a selector that demonstrably ranks failures, panel disagreement shows no detectable gain, and it falls below the registered detection bar. The upper bound remains the honest limit. The unfitted estimator's interval reaches $+0.073$, above the $+0.05$ this project declared worth acting on, so this cell is \emph{consistent with} the null and does not establish it. It is inconclusive as to equivalence, and clear as to the registered criteria, all three of which resolve without any post-hoc overrule.

\subsection{The registered endpoint: does $u$ add to $c$ out of fold?}\label{sec:endpoint}
The proposal's confirmatory quantity was the held-out $\DeltaAUROC$ of a logistic model $M_{c+u}$ over $M_c$. The 70/30 repository split never held ten test positives, so it was never eligible on Verified alone. We therefore compute it leave-one-repository-out, a declared substitution of the cross-validation scheme and not of the estimand. We report it per benchmark first, as registered, and then pooled, which was not registered.

\textbf{Per benchmark first.} Under the registered leave-one-repository-out logistic, adding $u$ changes out-of-fold AUROC by $-0.076$ [$-0.16$, $+0.08$] on Verified and $-0.022$ [$-0.13$, $+0.08$] on Multilingual (Table~\ref{tab:endpoint}). A two-parameter model refit on eight or thirty-six clusters is fragile. So three post-hoc robustness estimators sit beside it: the same logistic with five clustered folds; AUROC computed \emph{inside} each held-out repository and averaged by fold size; and a fixed unit-weight sum of the two standardized scores, which fits no coefficients. The unfitted estimator gives $-0.030$ [$-0.17$, $+0.25$] on Verified and $+0.048$ [$-0.07$, $+0.18$] on Multilingual. The two benchmarks disagree in sign under it, and every per-benchmark interval includes zero. The per-benchmark upper bounds are $+0.25$ and $+0.18$ on fixed weights.

\textbf{Pooled second, and labelled.} Pooling the 111 rows was added after registration. The three pooled estimators that use every row give $-0.030$ [$-0.10$, $+0.04$], $-0.014$ [$-0.09$, $+0.07$] and $+0.013$ [$-0.07$, $+0.12$] pooled. The loosest pooled upper bound is $+0.12$, from the unfitted estimator. We do not report any one of them as the estimate, because they disagree in sign. What they agree on is that every interval includes zero. The fourth, within-fold estimator answers a different question. It measures within-repository ranking, so it drops the 31 of 46 repositories whose committed rows are all-pass or all-fail, where no AUROC is defined. It covers 15 of 46 folds and 53 of 111 rows and gives $-0.119$ [$-0.31$, $+0.28$] pooled. That interval is wide because it uses half the rows, not because the estimator is wrong, and it is not a full-coverage bound.

The spread among estimators is itself informative. The fixed-weight variant reproduces the raw $\mathrm{AUROC}(-c)$ almost exactly (0.559 against 0.560 pooled). The logistic variants report $M_c$ at 0.48--0.50. Pooled out-of-fold probabilities from a logistic refit per fold are sensitive to fold calibration, so the unfitted combination is the rank-preserving check. Readers who prefer an assumption-free statement should take the fixed-weight row, $+0.013$ [$-0.07$, $+0.12$] pooled. The defensible statement is this: adding disagreement to the selector's score produces no detectable gain under any of the four estimators, with per-benchmark upper bounds of $+0.25$ and $+0.18$ and a pooled bound of $+0.12$ from the estimators that use all the data.

\textbf{At a review budget.} Flagging the top 5, 10 and 20\% of committed trajectories by $u$ catches 1, 1 and 3 of 12 failures on Verified (of 2, 3 and 7 reviewed) and 2, 2 and 8 of 35 on Multilingual (of 4, 8 and 15 reviewed). The selector's own score catches 2, 2 and 4, and 4, 6 and 10, at the same budgets (Table~\ref{tab:budget}; exploratory).
\begin{table}[t]\centering\scriptsize
\begin{tabular}{@{}llcccc@{}}\toprule
Estimator of the registered endpoint & Population & base & $+u$ & $\DeltaAUROC$ & 95\% CI \\\midrule
\multicolumn{6}{@{}l}{\emph{Per benchmark (the registered population; estimators labelled)}} \\
Logistic, leave-one-repo-out (registered) & Verified & 0.527 & 0.451 & $-0.076$ & $[-0.16, +0.08]$ \\
(pooled OOF probabilities) & Multilingual & 0.459 & 0.436 & $-0.022$ & $[-0.13, +0.08]$ \\
Logistic, 5 clustered folds (post hoc) & Verified & 0.644 & 0.455 & $-0.189$ & $[-0.28, +0.07]$ \\
 & Multilingual & 0.473 & 0.455 & $-0.018$ & $[-0.08, +0.05]$ \\
AUROC within fold, size-weighted (post hoc) & Verified & --- & --- & $-0.152$ & $[-1.00, +0.40]$ \\
(3/9, 12/37 folds; 22/34, 31/77 rows) & Multilingual & --- & --- & $-0.145$ & $[-0.38, +0.42]$ \\
Fixed unit weights, no fitting (post hoc) & Verified & 0.614 & 0.583 & $-0.030$ & $[-0.17, +0.25]$ \\
($z(-c)+z(u)$, train-fold scaling) & Multilingual & 0.561 & 0.610 & $+0.048$ & $[-0.07, +0.18]$ \\\midrule
\multicolumn{6}{@{}l}{\emph{Pooled over both benchmarks (added after registration; descriptive)}} \\
Logistic, leave-one-repo-out & Pooled & 0.484 & 0.454 & $-0.030$ & $[-0.10, +0.04]$ \\
Logistic, 5 clustered folds & Pooled & 0.504 & 0.491 & $-0.014$ & $[-0.09, +0.07]$ \\
AUROC within fold (15/46 folds; 53/111 rows) & Pooled & --- & --- & $-0.119$ & $[-0.31, +0.28]$ \\
Fixed unit weights, no fitting & \textbf{Pooled} & \textbf{0.559} & \textbf{0.571} & $\mathbf{+0.013}$ & $\mathbf{[-0.07, +0.12]}$ \\\bottomrule
\end{tabular}
\caption{The registered endpoint, $M_{c+u}-M_c$, under four estimators with a repository-clustered bootstrap. The per-benchmark leave-one-repository-out rows are the registered endpoint; the other three estimators are post-hoc robustness checks, and pooling the two benchmarks was itself added after registration. Point estimates disagree in sign; every interval includes zero. The within-fold estimator measures within-repository ranking only and covers about half the rows, so its interval is wide and is not a full-coverage bound. Among the three full-coverage pooled estimators the loosest pooled upper bound is $+0.12$; per benchmark the fixed-weight bounds are $+0.25$ and $+0.18$. Raw $\mathrm{AUROC}(-c)$ is 0.621 / 0.560 / 0.560.}\label{tab:endpoint}\end{table}

\subsection{Does classical static analysis do better?}\label{sec:static}
Lines added is a rhetorical baseline, not a deployable one. It measures size rather than structure, and an agent optimising against it would simply write shorter patches. The fair version of the question is whether the signals a linter already computes rank silent failures where the critics do not. We built twelve language-agnostic features from the committed diff alone: decision points and their density, maximum nesting, hunk count, files touched, net lines, error-handling and signature changes, comment ratio. On Verified we added six more from parsing each added hunk with Python's \texttt{ast} module, including whether the added code parses standing alone. All eight Multilingual languages get the lexical family; Verified is 100\% Python and gets both. Exploratory, and free.

The answer is no, in the same shape as everything else here. The strongest single feature on Verified is net lines added at 0.705 [0.51, 0.94]. It edges out lines added (0.665) and is the only structural feature anywhere whose interval excludes chance; on Multilingual it falls to 0.536. A leave-one-repository-out logistic over the whole feature set reaches \textbf{0.644 [0.49, 0.78]} on Multilingual, the highest number any signal reaches on that benchmark, above the selector's 0.560 and the panel's 0.565. The same model on Verified gives \textbf{0.436 [0.19, 0.60]}, worse than chance. The direction reverses across benchmarks, as the windowed statistic and the ruler did before it.

The endpoint tells the same story twice. Asked whether static analysis adds to the selector's own score, the leave-one-repository-out logistic reports $+0.169$ [$-0.01$, $+0.34$] on Multilingual, against a baseline of 0.459 where the raw value is 0.560. That is the depressed-logistic-baseline pattern of \S\ref{sec:endpoint}, and the unfitted estimator instead gives $\mathbf{-0.086}$ [$-0.26$, $+0.08$]. On Verified the two estimators are $-0.061$ and $+0.083$. Nothing survives both benchmarks and both estimators.

We report this because it changes what the null is about. It would be convenient to conclude that language models are bad at judging their own work. What the data supports is narrower and less comfortable. On this population, neither an eight-model critic panel nor a linter's worth of structural features separates the trajectories that pass from the ones that do not. The signal may not be cheaply available to anything. That is a different claim, and a more useful one for anyone deciding where to spend an inference budget.

\subsection{Are the passes real? Label contamination and the endpoint}\label{sec:luckypass}
Our positive class is harness-defined failure, and the harness errs in both directions. A \emph{false pass} is a patch that passes its tests without solving the task: a mislabelled negative, and the one error that could hide a real signal from us, since it inflates the apparent separability of $c$ and $u$ when the mislabelled rows are ones the detectors would have flagged~\citep{wang2025solved,agentlens2026}. A \emph{false fail} is a correct patch rejected by a brittle or over-specific test; it pushes the failure rate up. Neither direction has a guaranteed sign for the rate, so 35\% and 45\% are harness-defined rates, not lower bounds, and 84 of 111 rows are guarded by a single test (\S\ref{sec:taxonomy}). Nor is AUROC attenuated unconditionally: label errors unaligned with $c$ and $u$ attenuate it, while errors aligned with a detector inflate it. Adjudicating semantic correctness would need gold re-run with stronger tests, which we cannot afford, so we bound the false-pass direction with executed evidence already on disk and leave the false-fail direction unbounded.

The crude evasions are absent. No passing trajectory on either benchmark edited a file the reference test patch touches, and none edited any path matching a test-file convention. The harness restores test files before running, so tampering could not have worked, and nothing in our data suggests an agent tried. What remains is the subtler case: a patch that touches none of the files the reference patch touches and passes anyway. That is 0 of 22 passes on Verified and 4 of 42 on Multilingual, pooled 6.2\%. This is a proxy for the quantity that matters, not a measurement of it. So we read all four by hand against the issue text and the reference patch, the judgement a file-level heuristic cannot make. \textbf{Three are unambiguous alternative fixes}, and in each the agent's own comments name the root cause the reference patch addresses. In \texttt{gohugoio/hugo} the reference escapes \texttt{\#} before URL parsing, while the agent rewrote path escaping to preserve existing percent-encodings; both cite \texttt{url.Parse} treating \texttt{\#} as a fragment. In \texttt{immutable-js} the reference guards the slice factory, while the agent fixed the index resolver one level below it, correctly diagnosing that a bitwise coercion was folding \texttt{NaN} to zero. In \texttt{micropython} both raise the same \texttt{TypeError} for duplicate keyword keys, at different call sites. \textbf{The fourth we cannot clear}: \texttt{vuejs/core} is a five-line change to subscriber notification order where the reference patch alters batching and pause semantics, and it may pass the tests without addressing what the reference fixed. So 6.2\% is the bound the automatic flag gives, and \textbf{1.6\%}, one row in 64, is what inspection supports. The contrast with the failures runs the reassuring way: 10 of 35 Multilingual failures are disjoint from the reference patch, against 4 of 42 passes. Touching the files the reference touches goes with passing, as it should if the flag tracks anything real.

The endpoint survives the worst case. Dropping the four flagged passes moves the pooled leave-one-repository-out $\DeltaAUROC$ from $-0.030$ to $-0.053$ [$-0.107$, $-0.012$] and the unfitted estimator from $+0.013$ to $-0.007$ [$-0.10$, $+0.10$]. Relabelling them as failures instead, the more punishing choice, gives $-0.024$ under both. $\mathrm{AUROC}(u)$ falls from 0.542 to 0.516 and to 0.484 respectively. Nine of the ten scenario-by-estimator cells move the result further from the safeguard working. The exception moves 0.006 towards zero, from $-0.030$ to $-0.024$, and no cell becomes positive. So label contamination of the kind this literature documents cannot be what produced our null. We note the asymmetry honestly: this check can only rule contamination out as an explanation of a null, and could not have rescued a positive.

\subsection{A ruler beats the critics --- on one benchmark}
\begin{figure}[t]\centering\includegraphics[width=\linewidth]{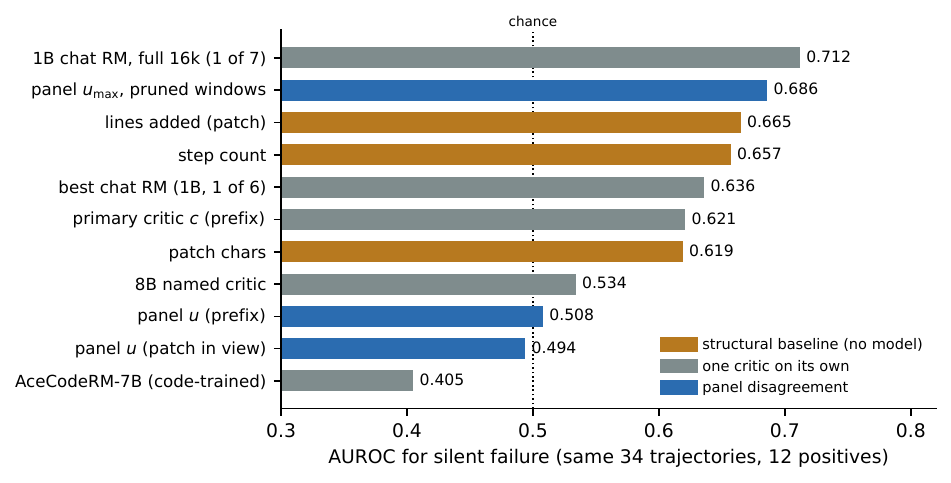}
\caption{\textbf{On the pilot, two integers beat almost every model we ran.} Same 34 trajectories, same 12 positives. Gold bars need no model at all. Two bars exceed them, one critic's own score at full 16k (0.712) and the pruned-window $u_{\max}$ (0.686); both fell to chance on the replication. Exploratory (declared as such): the covariates were registered as controls, not baselines.}\label{fig:ruler}\end{figure}

Two integers, read off the diff and the transcript with no model at all, rank silent failures better than every reward model at 4k and every single-window disagreement statistic at any length (Fig.~\ref{fig:ruler}). They are lines added in the patch, 0.665, and agent step count, 0.657. Bigger patches and longer trajectories fail more. The paired gap over the primary $u$ is $+0.16$ [$-0.11$, $+0.36$], exploratory, on twelve positives. Individual critics do cross this bar once they see the solution at length (\S\ref{sec:windows}). The panel's disagreement never does on a single window, and adds nothing to the ruler out of fold. We propose lines-added as the baseline any audit statistic must clear before it is worth a confirmatory run (power for that paired test is in \S\ref{sec:limits}).

\section{Mechanism: stable critics, uninformative disagreement}\label{sec:mechanism-e2}
\begin{figure}[t]\centering\includegraphics[width=\linewidth]{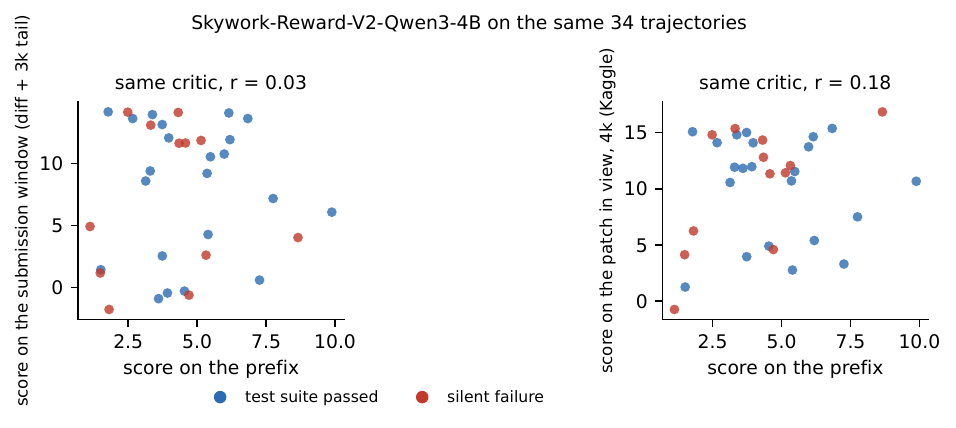}
\caption{\textbf{The same critic, the same trajectory, two different excerpts --- and almost unrelated scores.} The primary selecting critic's score on the trajectory prefix (x) against its score on two other windows of the same trajectory (y) --- because the windows contain different things (see Fig.~\ref{fig:stability}).}\label{fig:instab}\end{figure}
\begin{figure}[t]\centering\includegraphics[width=\linewidth]{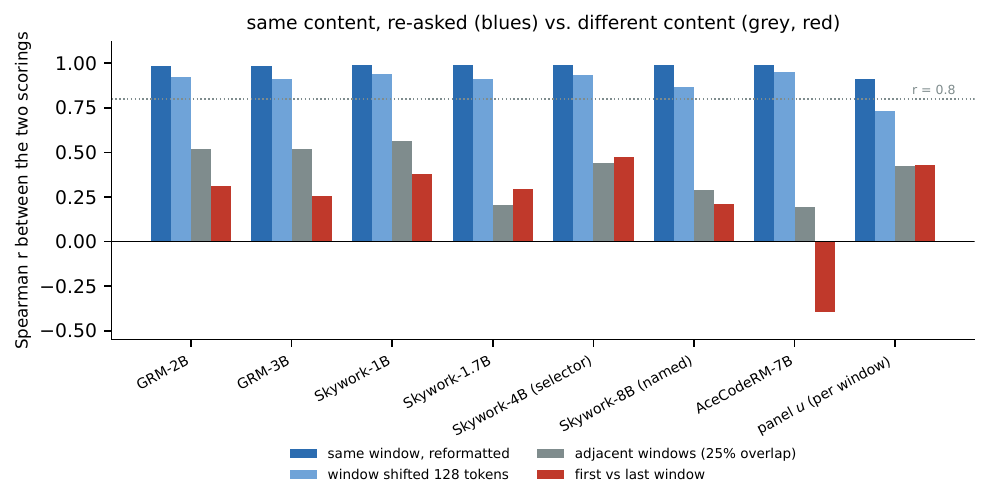}
\caption{\textbf{The critics are not noisy: they react to content.} Re-ask the same critic the same question and it answers the same way; change which part of the trajectory it reads and it does not. Each critic re-scored every Amendment-3 window after a content-preserving reformatting (headers re-cased, pruning marker reworded, one neutral line prepended) and after a 128-token shift. Spearman $r$ over 65--73 windows. The same critic on the same content is essentially deterministic; on adjacent or distant windows it is not.}\label{fig:stability}\end{figure}

Fig.~\ref{fig:instab} shows the same reward model scoring the prefix and the patch of one trajectory, with correlation 0.03--0.18. That alone cannot distinguish critic noise from windows that legitimately contain different information. A pre-registered test--retest (the stability amendment, with the reading fixed in advance) separates them. Re-scoring the identical window after a reformatting that changes no information, every critic reproduces its ranking at $r=0.98$--$0.99$; after a 128-token shift, at $0.86$--$0.95$; the per-window panel $u$ itself at $0.91$ and $0.73$. Adjacent windows with 25\% overlap correlate at $0.20$--$0.56$, and first against last at $-0.39$ to $0.47$. These critics are stable instruments responding to what is in front of them. The prefix score is a judgment of the problem; the patch score is a judgment of the patch; they differ because the inputs do.

The failure is in the statistic, not the critics. A panel's disagreement is large when its members' rank-normalized scores spread out, and they spread out for reasons that have nothing to do with correctness: different critics are calibrated to different aspects of a window. A two-way decomposition of the rank-normalised score matrix on the committed rows makes this concrete. Critic location is removed by the rank normalisation (under 1\% of the sum of squares); a shared trajectory level accounts for 29--44\%; and the remaining 56--71\% is residual critic-by-trajectory variation, inseparable from cell-level score noise with one score per cell. That residual supplies the within-trajectory spread disagreement is computed from (post hoc; \S\ref{sec:limits}). The signal the critics carry individually (0.71--0.75 at length) is averaged away, not amplified, by measuring how much they disagree. Windowed $u_{\max}$ recovers some of it, plausibly because the maximum over windows behaves partly like a max over the critics' own low scores; its exploratory single-critic analogues (Fig.~\ref{fig:windows}, right) are consistent with that.

The proposal named a mechanism for when a panel should work, errors that are not correlated, and promised to test it by comparing quality-matched panels of differing error correlation. We can now report it. We formed all 35 four-member panels from the seven reward models that scored every candidate at all three lengths (the 32B has no 4k pass). For each panel we measured its mean individual AUROC, the mean pairwise correlation of its members' errors, and its $\mathrm{AUROC}(u)$. Two things emerge. First, and more important: \textbf{no panel falls below this statistic's independence floor.} Every one of the 35 panels has pairwise error correlation between 0.71 and 0.89 on Verified and between 0.74 and 0.84 on Multilingual. Two qualifications on that statistic, found post hoc. Its lower edge coincides with the 0.71--0.72 (Verified) and 0.74--0.75 (Multilingual) that critics independent of the label and of each other would show, because every critic's error shares the label term. Its upper edge survives permuting the label (0.90 and 0.85 on average over 200 permutations), so the top of the band is dependence among the critics' rank scores, which the statistic does not separate into shared error and shared signal. The statistic therefore exposes no panel with less dependence than its uninformative baseline. Above that floor it detects dependence among rank scores, which it cannot separate into shared error and shared signal. This is what the correlated-judge literature predicts~\citep{goel2025great,kim2025correlated,kohli2026nine}, and we can now state it as a measurement on this population rather than an expectation. Second, within that narrow range error correlation does not predict panel performance: the partial correlation with $\mathrm{AUROC}(u)$, controlling for panel quality, is $-0.11$ on Verified and $+0.08$ on Multilingual, opposite in sign and both near zero.

A related check narrows the claim in the other direction. If the panel held information that disagreement merely failed to extract, a combination of its four raw scores should beat their spread. Out of fold and without fitted weights, a unit-weight sum of the standardised scores ranks failures at 0.57 on Verified and 0.59 on Multilingual against 0.50 and 0.57 for disagreement. That is modestly above the spread, and below what single critics reach at length (\S\ref{sec:carry}). A fitted logistic combination is unstable across benchmarks (0.64 and 0.38 out of fold). So the panel does carry some of what disagreement discards, and a fixed combination recovers only part of it.

\FloatBarrier
\section{Limitations and declared deviations}\label{sec:limits}
\begin{itemize}[leftmargin=1.2em,itemsep=1pt]
\item \textbf{One disagreement statistic; one kind of failure.} Disagreement here is the sample standard deviation of four rank-normalised scores from off-the-shelf chat-preference reward models whose pairwise error correlation sits at 0.71--0.89. Five other functions of the same panel scores did no better (Table~\ref{tab:altu}; best 0.601), but richer notions, such as which critics disagree and about what, were not tried. Failures that tests cannot see, such as unauthorised actions or departures from the user's instructions, were out of scope; disagreement may be more informative there. Every claim about disagreement is scoped to this panel and this measure.
\item \textbf{Power, once.} Forty-seven positives give single-AUROC intervals of $\pm0.25$ (Verified) and $\pm0.14$ (Multilingual). On the registered endpoint the bound is $+0.04$ pooled for the leave-one-repository-out logistic, $+0.12$ pooled across the three full-coverage estimators of it, and $+0.25$ on Verified alone (Table~\ref{tab:endpoint}). On single-protocol comparisons it is $+0.22$, and the widest interval in the sweep reaches $+0.63$, on the code-trained critic's 16k re-selection over eleven positives. We quote the loosest that applies to the population in question. Verified is 500 instances over 12 repositories (django 46\%). From six public submissions the ICC of resolution by repository is 0.033--0.053, an effective $n$ of 64--95 of 500 (Fig.~\ref{fig:pilot}). The paired ``beat the ruler by 0.10'' test therefore has power $\approx$0.3 on Verified at any $n$, which is why the replication changed repositories rather than instances. Clustered bootstraps with nine clusters are anti-conservative; null-calibrated coverage is in the record. Roughly twenty-five analyses were run on the twelve Verified positives without multiplicity correction; the replication is the correction. The study supports failure to reject and an upper bound, not equivalence to chance.
\item \textbf{Where the incremental question is actually tested.} The primary selector is a 4B chat reward model. On Multilingual it has no signal in either arm (0.43 unselected, 0.51 committed), so ``beyond the selector'' there is close to ``beyond nothing''; on Verified it does have signal, but there are twelve failures. The strong-selector amendment re-selects with \texttt{gpt-5}, which ranks the pool at 0.71 on both benchmarks, and finds the same direction (\S\ref{sec:selector}); neither selector is a deployed-grade trajectory verifier. The agent is \texttt{gpt-5-mini} at 40 steps throughout the main study (the 100-step amendments aside). Failure structure may differ for stronger agents or for a verifier trained on labelled failures.
\item \textbf{Selection did not detectably concentrate failure here.} The unselected-candidate control shows the committed candidate failing no more often than a passed-over one on either benchmark, with the Multilingual interval admitting a three-point increase. Selection did operate over materially different patches. Across the candidates of an instance, mean pairwise overlap of changed lines was 0.18 on Verified and 0.22 on Multilingual, near-identical pairs (overlap above 0.9) occurred in 6\% and 3\% of instances, and the selector's own scores spread within an instance with a mean standard deviation of 2.34 and 1.35 (post hoc). The proposal's premise, that selection \emph{enriches} the committed set for critic mistakes, is therefore not demonstrated for this selector. What is observed, on one benchmark, is that the selector's score ranks failures less well among its picks than among its rejects (0.81 to 0.61 on Verified; paired gap [$+0.03$, $+0.57$], post hoc). With \texttt{gpt-5} the gap is 0.035 against a registered bar of 0.10, so the consumption bar fails there.
\item \textbf{Critic classes, and a registered narrowing we decline.} Six chat-preference RMs, two code-trained RMs and five LLM judges from one vendor across two model generations; the 32B ran at 8k on most rows. The single-judge bar registered that if the best single LLM judge cleared 0.665 the paper's claim would narrow to \emph{reward-model} critics. It did clear it (0.752), and we do not narrow the claim, for a stated reason: the claim is about \emph{disagreement}, and judge disagreement failed its own bar on both benchmarks (0.528 and 0.514) and fell further with a newer judge generation (0.41). A capable judge's own score is a good detector; that is reported. Readers who prefer the registered narrowing should read every claim about disagreement as scoped to reward models, and the judge results as a same-direction extension. Cross-vendor judges and trained trajectory verifiers were not run.
\item \textbf{Gold is the harness verdict.} It accepts some incorrect patches and rejects some correct ones~\citep{wang2025solved,rajan2026auditing,agentlens2026}. Headline claims are about harness-defined failure. The false-pass direction is bounded in \S\ref{sec:luckypass} (6.2\% flagged, 1.6\% supported on inspection); the false-fail direction is not bounded. Failure rates are therefore neither lower nor upper bounds, and AUROC is attenuated only by label errors unaligned with $c$ and $u$.
\item \textbf{A capable open-weight agent was tested; the axis ran; no critic qualified as its selector.} \texttt{DeepSeek-V4.1-Flash} is the more capable agent (unconditional failure rate 0.200 against 0.579 for \texttt{gpt-5-mini} at the same 100-step budget, four attempts per instance against one), but no critic cleared the registered selector bar of 0.65, so the disagreement endpoint on that axis is descriptive only: $\mathrm{AUROC}(u)$ 0.544 and 0.502, primary $\Delta$AUROC $+0.020$ [$-0.120$, $+0.149$] and $+0.032$ [$-0.079$, $+0.140$], with 17 and 19 committed failures under the registered floor of 20. The reading is not that the null extends to capable agents; it is that the premise of critic selection was not met by any instrument in this study on this agent. The full record of the capability pilots, the gates, the tie rule and the deviations is Appendix~\ref{sec:axis}.
\item \textbf{A corrected population defect in the strong-selector amendment.} The selector-axis analysis originally filtered its population by the 4B-committed candidate's agent-declared-complete flag rather than the \texttt{gpt-5}-committed candidate's. Corrected, Multilingual gains 16 eligible instances (85 to 101 rows, 32 to 44 failures); the consumption bar moves from pass to fail, $\mathrm{AUROC}(u)$ from 0.614 to 0.591, and the leave-one-repository-out endpoint from $+0.375$ with a collapsed baseline to $+0.012$ with a sound one. Verified is unaffected, as is the earlier 8B re-selection. The correction is dated in the registration file and the regenerating script is released; it changes registered verdicts, so it is declared here rather than folded silently into the numbers.
\item \textbf{Post-hoc analyses.} Pooling the two benchmarks, the review-budget operating points, the single-judge increment, the judge-plus-disagreement check, the paired interval on the Verified selector gap, the diversity-versus-error-correlation comparison, the learned-combiner check, judge calibration, selection pressure at $n{=}2$ versus $n{=}4$, cross-benchmark transfer, agent self-verification as a feature, a margin-stratified check, the failure taxonomy of \S\ref{sec:taxonomy}, the label-contamination bound of \S\ref{sec:luckypass} and the static-analysis baseline of \S\ref{sec:static} were all run after the confirmatory results and are reported without multiplicity correction.
\item \textbf{Input length and windows.} The primary scored a 4k prefix; the six chat RMs were scored at a true 8k and 16k; \texttt{AceCodeRM-7B} fell back to 4k on 153/164 rows. Pruning left most trajectories at one to three windows; $u_{\max}$ is a maximum of noisy statistics and biased upward under the null.
\item \textbf{Declared deviations.} 41 instances, not 50 (generation stalled on host disk; the missing nine were set by list order). The structural-model amendment's registered difficulty control was a near-oracle (0.95) and was replaced by a labelled structure-only base. The replication's \$15 generation cap was exceeded (\$18.30; the account's rate limit killed 138 partial trajectories) because stopping at 420/456 would have dropped the harder instances first. 26\% of replication candidates submitted no patch; 7 committed patches were ungradable and excluded. The endpoint's cross-validation scheme was substituted (leave-one-repository-out for the registered 70/30 split) because the split never held ten test positives.
\end{itemize}

\FloatBarrier
\section{Related work}
\paragraph{Best-of-$n$, Goodhart and the winner's curse.} Selecting the argmax of a learned proxy over-optimizes it~\citep{gao2023scaling,beirami2024theoretical}; at inference time the effect appears as reward hacking that grows with $n$~\citep{khalaf2025inference,stroebl2024inference,brown2024monkeys} and can be mitigated by pessimism~\citep{yu2026caution}. The statistical form is the optimizer's curse~\citep{smith2006optimizer}; selecting on a noisy score and then studying the selected set is selection bias in the structural sense~\citep{hernan2004structural}. Two recent notes make the evaluation consequence explicit: success counted before an answer is chosen is not deployed success~\citep{emadi2026scaling}, and best-of-$n$ degrades calibration even under a perfect ranker~\citep{trilemma2026}. Our estimand is this consequence for auditors.

\paragraph{Reward-model uncertainty and ensembles.} Ensembles mitigate but do not eliminate over-optimization~\citep{eisenstein2023helping,coste2023reward}; uncertainty-aware reward models~\citep{lou2024urm} and calibrated process reward models~\citep{park2025calibration} change \emph{selection}. We ask a different question --- given the trajectory the selector already committed, does a disjoint panel's disagreement carry residual information --- which none of these evaluate.

\paragraph{Correlated judges and panel effective size.} Capable models make correlated errors~\citep{goel2025great,kim2025correlated}; judge panels supply few effective votes~\citep{kohli2026nine,hossain2026agreement}; common-mode error is not identifiable from internal scores~\citep{afrin2026ensembles}; consensus can rival trained verifiers where errors are decorrelated~\citep{verga2024juries,liu2026jury} and disagreement can be structured into a confidence estimator~\citep{jiang2026discouq}. On code, verification helps only on margin-pivotal cases and a single round of debate erases the disagreement it needs~\citep{shu2026pivotal,shu2026unanimity}. These predict our null; we supply an executed-gold instance on selected agent trajectories.

\paragraph{Process and outcome verifiers.} Step-level supervision~\citep{lightman2023verify,wang2024mathshepherd}, generative verifiers~\citep{zhang2024genrm} and agent PRMs~\citep{xi2025agentprm} score and select; they are not evaluated as residual auditors of a selected set.

\paragraph{SWE agents, verifiers and gold.} SWE-bench and its Verified and Multilingual subsets~\citep{jimenez2024swebench,swebenchverified2024,yang2025multilingual}, with mini-SWE-agent as the reference scaffold~\citep{miniswe2025}, are our testbed; SWE-smith, SWE-Gym and R2E-Gym supply training data and verifiers~\citep{yang2025swesmith,pan2024swegym,jain2025r2egym}; Agentless questions the need for agency at all~\citep{xia2024agentless}. Execution-free critics and reward models for SWE trajectories~\citep{yadavally2025critics,shum2025swerm} are evaluated on discrimination, calibration and test-time scaling over candidate pools; trained failure locators and prefix monitors~\citep{rahman2026scout,wang2026failfast} and sequential-testing verifiers~\citep{sadhuka2025evaluator} target failure directly. None conditions on an upstream selector. Afrin and Shihab~\citep{afrin2026ensembles} prove that response-dependent common-mode error is not identifiable from internal scores; SWE-RM~\citep{shum2025swerm} and Scout~\citep{rahman2026scout} evaluate selectors and verifiers over candidate pools; this paper measures the residual value of a second signal on the trajectory a selector commits, against the selector's own score, with executed gold. The gold itself is imperfect: accepted patches can fail developer tests, test suites can be weak, and passing runs can be lucky~\citep{wang2025solved,rajan2026auditing,agentlens2026,wang2026horizon}.

\paragraph{Agent failure and self-uncertainty.} Agents declare success falsely~\citep{advani2026silent}, are overconfident about their own success~\citep{kaddour2026agentic}, and their early uncertainty does not predict failure~\citep{li2026laststep}; online auditors have been trained for multi-agent settings~\citep{zhang2026agentforesight}. Semantic entropy and self-knowledge~\citep{farquhar2024semantic,kadavath2022know} and selective classification~\citep{geifman2017selective} are the uncertainty tools these build on; long-context position effects~\citep{liu2024lost} bear on what a critic sees in a window.

\paragraph{Reward models used.} Skywork-Reward-V2~\citep{liu2025skywork2}, GRM~\citep{yang2024grm} and AceCodeRM~\citep{zeng2025acecoder}, chosen by RewardBench standing~\citep{lambert2024rewardbench,malik2025rewardbench2}.

\paragraph{Methodology.} Paired AUROC comparison for nested models should not use the DeLong test~\citep{demler2012misuse,pepe2013testing}; clustered ROC methods~\citep{obuchowski1997nonparametric} and decision curves~\citep{vickers2006decision} inform our analysis. The pre-registration trail follows the registered-report tradition~\citep{nosek2018preregistration,chambers2022registered}.

\section{Conclusion}
A third to a half of what a reward-model critic confidently committed on two SWE benchmarks was broken under the harness. Adding the panel's disagreement to the selector's score changed out-of-fold AUROC by $-0.076$ on Verified and $-0.022$ on Multilingual under the registered estimator, with every interval including zero; pooled after the fact, the estimates range from $-0.030$ to $+0.013$ and the loosest pooled 95\% upper bound is $+0.12$ AUROC. That bound remains above the $+0.05$ we declared actionable, so the result is a failure to detect a replicable gain, not equivalence or evidence that the gain is absent. Establishing equivalence would need roughly five times the failures, and a more capable agent produces fewer of them. One configuration crossed its bar on the pilot, maximum disagreement over pruned windows at 0.686 on twelve positives; it did not survive replication. The critics are stable and content-driven, and given the solution at length the best frontier judge ranks silent failures at 0.78--0.83. Post hoc, that judge's own score added to the selector raises detection by $+0.17$ pooled, and adding disagreement to the judge lowers it. In these samples the critics' \emph{disagreement} did not reveal the missing information. Anyone building an escalation trigger for critic-selected agents should validate it where it will be used: on the selected population, against the selector's own score, with executed gold and clustering on the real dependence unit. The stronger-selector cell is consistent with the same null but does not establish it; the capable-agent cell is descriptive only because no critic cleared the selector bar of 0.65.

\bibliographystyle{plainnat}
\bibliography{refs}

\appendix
\section{Chronology and cost}
\footnotesize
\begin{tabularx}{\linewidth}{lXr}\toprule
Stage & What & Cost \\\midrule
Freezes, defects, calibrated power & 18 regression tests & \$0 \\
HumanEval+ pilots 1--3b (instrument validation) & 40 tasks, $n\in\{4,16\}$, 2 judges $\to$ 4 RMs $\to$ RM selection & \$0 \\
SWE-bench infrastructure without admin rights & Colima + Rosetta + swebench 5.x; three oracle controls & \$0 \\
SWE-bench pilot & 164 gpt-5-mini candidates, 41 instances, official gold & \$3.65 \\
Amendment 1 (submission window) & local, 5 RMs & \$0 \\
Amendment 2 (Kaggle 2$\times$T4) & 7 critics, 164 candidates, two re-selections graded & \$0 \\
Amendments 2 (true 16k) and 3 (Algoverse L4) & 7 critics $\times$ 164 candidates; 7 critics $\times$ 34 windowed rows & \$0 \\
Amendments 4a, 4b, 4d (local; L4 stage 5) & incremental-value model; test--retest 7 critics $\times$ 3 variants; 8k ladder point & \$0 \\
Amendment 4c (OpenAI API) & 3 judges $\times$ 2 conditions $\times$ 34 & \$1.96 \\
Modal (A100-80GB; CPU sandboxes) & AceCodeRM-32B $\times$ 164 + windows; official gold for 9 re-selected patches & $\approx$\$3 \\
Amendment 4f control (Modal) & official gold for 144 unselected candidates, both benchmarks & $\approx$\$8 \\
Amendment 4e replication (OpenAI + Modal) & 456 trajectories, 114 instances, 41 repos; 7 critics at 4k/16k/windows; gold with 3 oracle pairs & \$18.30 + $\approx$\$8 \\\bottomrule
\end{tabularx}

\section{Glossary and the shape of the study}
\footnotesize
\textbf{Reading the figures.} Colour means the same thing throughout: \textcolor[HTML]{2b6cb0}{\textbf{blue}} is panel disagreement, the signal under test; \textcolor[HTML]{7f8c8d}{\textbf{grey}} is a single critic acting alone; \textcolor[HTML]{b7791f}{\textbf{gold}} is a baseline that needs no model at all (lines added to the patch); \textcolor[HTML]{c0392b}{\textbf{red}} marks silent failures or the most distant comparison in a panel. Every AUROC axis carries a dotted line at 0.5, marked \emph{chance}; a gold line, where one appears, is the structural baseline a signal has to beat to be worth deploying.

\bigskip
\begin{tabularx}{\linewidth}{@{}lX@{}}\toprule
Term & Meaning in this paper \\\midrule
\emph{trajectory} & one complete attempt by the agent at one task: everything it read, ran and wrote, ending in a patch \\
\emph{critic} (reward model, judge) & a model that reads a trajectory and returns a number meaning ``how good is this''. Off-the-shelf; not trained by us \\
\emph{best-of-$n$ selection} & generate $n$ attempts, score each with one critic, keep the highest. Here $n=4$ \\
\emph{committed} / \emph{silent failure} & the attempt the critic kept; a silent failure is one the agent declared finished, the critic ranked best, and the hidden tests reject \\
$c$ & the selecting critic's score of the committed trajectory \\
$u$ (disagreement) & how much the audit panel disagrees about the committed trajectory: the spread of members' scores after each is put on a common scale \\
\emph{gold} & the verdict of the project's own test suite, run in a container. Not a model's opinion \\
AUROC & the chance a randomly chosen failure is ranked above a randomly chosen success. $0.5$ is a coin flip, $1.0$ is perfect \\
\emph{pre-registration} & writing down the analysis and its pass/fail thresholds, dated, before the data exists \\\bottomrule
\end{tabularx}

\bigskip
\begin{tabularx}{\linewidth}{@{}lXX@{}}\toprule
Stage & What we expected & What happened \\\midrule
Proposal & disagreement would flag failures the selector missed & --- \\
Pilot (Verified) & --- & 35\% silent failures; disagreement at chance; patch size beat every critic \\
Amendments 1--2 & a longer look, or a better critic, would help & neither did, across 4k--16k and eight critics \\
Amendment 3 & reading the trajectory in windows would help & the only \emph{disagreement} statistic that crossed the structural bar, on 12 failures \\
Amendments 4a--4d & structure and stability diagnostics & no critic adds value beyond patch size; critics are stable, so the earlier ``instability'' explanation was wrong and was withdrawn \\
Amendment 4e & replicate on 41 repositories (37 analysed) & every promising Verified number fell to chance, including the windows and patch size \\
Amendment 4f & selection concentrates failures & it does not; but it does consume the selector's own signal \\
Registered endpoint & --- & disagreement adds nothing to the selector: pooled bound $+0.12$ AUROC \\\bottomrule
\end{tabularx}
\normalsize

\section{How the claim changed under scrutiny}\label{sec:history}
\footnotesize
The primary analysis was pre-registered; the write-up was not, and a negative result is easy to reverse-engineer once the data is in. This appendix is the audit trail. Every draft of this paper is a commit in the released repository, and the table records what each one changed about the claim rather than about the prose.

Two features of it are worth stating, because they are the reason we offer it. The direction of travel is monotone: every revision narrowed the claim, weakened a number, or withdrew one, and none strengthened one. And the two corrections that mattered most were self-inflicted rather than requested. The mechanism announced in v0.1 was refuted by our own test--retest data in v0.2, before any reviewer saw it. The single-estimator bound reported in v0.5 was replaced in v0.6 by four estimators because we could not defend relying on one, and that decision is what made the Amendment 5 anomaly visible two days later, where a single estimator would have reversed the paper's conclusion. We first attributed that anomaly to the estimator; a later audit found the real cause was a defect in the population, and the entry for v0.9.3 records it. Readers should discount the claim for the fact that its author chose the analyses; they can at least see which way the choices went.

\medskip
The full dated record, one row per draft version, is \texttt{paper/CLAIM\_HISTORY.md} in the repository; this table is its summary, one row per release.
\begin{longtable}{@{}llp{0.66\linewidth}@{}}\toprule
Draft & Date & What changed about the claim \\\midrule
v0.1 & 24 Sep & First draft: one benchmark, nine repositories; claimed disagreement fails and explained it by critic instability. \\
v0.2--v0.3 & 24--25 Sep & Test--retest withdrew the instability mechanism ($r\geq0.98$); LLM-judge panel, a 32B code-trained critic and the true 16k context added, none helped; replication on 41 instances and 37 repositories, where every Verified positive fell to chance. \\
v0.5--v0.6.1 & 25 Sep & The registered endpoint computed for the first time; rank-normalisation leak fixed; one LORO estimator replaced by four; the reported bound became the loosest pooled one, $+0.12$, with $+0.25$ per benchmark given separately. \\
v0.9--v0.9.2 & 25--27 Sep & Readability pass with eleven numerical errors and four figure-versus-table inconsistencies fixed; the consistency checker added; external review found a cell reported inconsistently with its named estimator. \\
v0.9.3--v0.9.8 & 27 Sep & A population defect in Amendment 5 flipped S-P2 from pass to fail; PI and code-path audits corrected captions, a tier-15 bound ($+0.45\to+0.63$) and a train-fold misalignment; the Amendment 7 readout was found to be a no-op and rebuilt. \\
v0.9.9--v0.9.11 & 27--30 Sep & A classical static-analysis baseline answered two reviewer objections; a statistical-validity audit removed ``the null replicates'' language; a committed bite test perturbs every value the checker reads and requires it to fail (42 of 148 were unpinned). \\
v0.9.12--v0.9.13 & 1 Oct & Amendment 10 ran on its registered date: the capable open-weight agent failed the functioning gate by one instance at 40 steps; reporting completed against the registration. \\
v0.9.14--v0.9.18 & 1 Oct & The submission cut was found shipping defects the long paper had fixed; the agent axis's predictions named as registered and unanswered; Amendments 11 and 12 ran at 100 steps (DeepSeek qualified; GLM-5.3 cut by an unnamed cost cap and not evaluable). \\
v0.9.19 & 3 Oct & Amendment 13 ran: 456 attempts on the registered 114 Multilingual instances, all graded; A7-P1 passed, the selector gate failed (no critic above 0.65), committed sets under the floor of 20; descriptive only. Three deviations and two addenda recorded. \\
v0.9.20--v0.9.22 & 3--13 Oct & External review of a post-hoc critic-demeaning analysis (not adopted) surfaced defect \#23 (a pass-direction panel sum scored as a failure detector); the mechanism sentence now quotes the two-way decomposition, the error-correlation band carries its independence floor, selection is shown to have operated over different patches, and the capable-agent comparison is stated per attempt; an independent recomputation of every headline number from the raw files (11 Oct) reproduced all of them and fixed three presentation gaps: the abstract's two-decimal Multilingual AUROC was a double rounding (now 0.565), the judges' tie rule at the top score was unstated (now stated, with the pick rate under the other rule), and this table's closing rule had been printing as a stray word; the 6 Oct retitle had reached only this version, so the cut, the IEEE build and the symposium abstract carried the old title for a week (now derived from one source). \\
v0.9.23 & 28 Oct & Freeze for arXiv: empty post-abstract banner box removed; unused \texttt{pending}/\texttt{todo} macros dropped; title banner marked Frozen for arXiv; dates synced to 28 Oct. No claim or number changed. \\
v0.9.24 & 9 Nov & Symposium reviews applied: rows accounted for (41 to 34, 114 to 77), a plain-language glossary for $u$, $-c$ and LORO, the four panel models named, the attempt counts made explicit, pooling labelled as added after registration, the Amendment 5a population distinguished from the replication set. One post-hoc analysis added at reviewers' request: a single strong judge's own score added to the selector gives $+0.17$ [$+0.10$, $+0.25$] pooled, so the critics' judgments carry where their disagreement did not. \\
v0.9.25 & 8 Dec & Six peer reviews applied (symposium and workshop). No registered number changed. Per-benchmark endpoints now lead the abstract and \S\ref{sec:endpoint}, with estimators named and the pooled $+0.12$ labelled post hoc beside the per-benchmark $+0.25$ and $+0.18$; the incremental endpoint is primary and M3 a diagnostic; the intercept-cancellation explanation was removed; headline claims refer to harness-defined failure and false passes are separated from false fails; the selector gap on Verified carries a post-hoc paired interval [$+0.03$, $+0.57$]; review-budget counts added; a post-hoc judge-plus-disagreement check added ($-0.07$ [$-0.15$, $+0.01$] pooled); amendment codes moved to Appendix~\ref{sec:registry}; draft history moved here; the capable-agent record moved to Appendix~\ref{sec:axis}. \\\bottomrule
\end{longtable}

\medskip
No drafts were labelled v0.7 or v0.8; the label advanced from v0.6.1 to v0.9 in a single step and the intervening work is grouped under v0.9 above.

\medskip
\textbf{Withdrawn readings, kept here rather than in the argument.} Draft v0.1 read the low prefix-versus-patch correlation of Fig.~\ref{fig:instab} as evidence that these critics ``do not hold a judgment'' of code correctness; the stability amendment's test--retest (\S\ref{sec:mechanism-e2}) withdrew that claim before any reviewer saw it. An earlier version of this sentence reported the unit-weight sums in the pass direction (0.43 and 0.41) and concluded the panel carried little; that was a sign-convention error, recorded as defect \#23. This explains the earlier false positive too. On HumanEval+ with an LLM-as-judge critic, we briefly observed $u=0.69$ and a ``Goodhart signature'' of the critic below chance. Both were artifacts of a critic with three output values on three positives; with a real reward model selecting, both vanished. We withdrew the claim in the record before running the SWE-bench pilot, as we withdraw the instability claim here.
\normalsize

\section{The full pilot ladder}\label{sec:ladder-full}
Every pre-registered primary and amendment on the pilot, on the same 34 trajectories and 12 positives; the body shows three rows (Table~\ref{tab:ladder-short}).
\begin{table}[h]\centering\footnotesize
\begin{tabular}{lcccc}\toprule
Configuration & $\mathrm{AUROC}(u)$ & $\mathrm{AUROC}(-c)$ & M3 & 95\% CI \\\midrule
Primary: 4k prefix, 4 chat RMs & 0.508 & 0.621 & $-0.114$ & $[-0.37, +0.22]$ \\
\quad robustness, $m{=}3$ family-disjoint & 0.545 & 0.621 & $-0.076$ & $[-0.39, +0.23]$ \\
Submission window: diff + last 3k tok & 0.458 & 0.530 & $-0.072$ & $[-0.35, +0.13]$ \\
Patch in view (4k), 4 chat RMs & 0.494 & 0.621 & $-0.127$ & $[-0.28, +0.11]$ \\
\quad + AceCodeRM-7B as 5th auditor & 0.473 & 0.621 & $-0.148$ & $[-0.30, +0.10]$ \\
8B named critic selecting; disjoint panel & 0.455 & 0.602 & $-0.148$ & $[-0.49, +0.26]$ \\
\quad the same at a true 16k (33 rows) & 0.483 & 0.736 & $-0.252$ & $[-0.47, +0.28]$ \\
Code-trained critic selecting; 5-RM panel & 0.542 & 0.472 & $+0.069$ & $[-0.21, +0.45]$ \\
\quad the code-trained critic at 16k (33 rows) & 0.607 & 0.463 & $+0.145$ & $[-0.11, +0.63]$ \\
Full trajectory, true 16k, 4 chat RMs & 0.439 & 0.621 & $-0.182$ & $[-0.38, +0.17]$ \\
LLM judges (gpt-5 family), patch in view & 0.528 & 0.621 & $-0.093$ & $[-0.30, +0.10]$ \\
\quad execution-aware (+ last 6k tok) & 0.640 & 0.621 & $+0.019$ & $[-0.28, +0.16]$ \\\midrule
Pruned overlapping windows, $u_{\max}$ & \textbf{0.686} & 0.621 & $+0.064$ & $[-0.11, +0.33]$ \\\bottomrule
\end{tabular}
\caption{The pre-registered primary and all amendments. Columns are M1, M2 and M3 $=$ M1 $-$ M2 (\S2). Same 34 trajectories and 12 positives, except the re-selection rows: the 8B re-selection has 12 positives; the 4k code-trained re-selection has 11 among 34; and the two 16k re-selections have 11 each among 33, each excluding a different ungradable patch. M2 is the selecting critic's own score at the row's input where it was re-scored, otherwise the primary $c$. CIs are repository-clustered bootstraps on the paired difference. Only the last row's $u$ clears the structural bar of 0.665 (\S\ref{sec:windows}); in the M2 column only the 16k re-selection's own score, 0.736, exceeds it.}\label{tab:ladder}\end{table}

\section{Operating points, alternative disagreement statistics, and the post-hoc checks}\label{sec:ops}
\footnotesize
\emph{Exploratory; not pre-registered.} The escalation-trigger framing implies a review budget. Table~\ref{tab:budget} gives the failures caught over the trajectories reviewed when the top 5/10/20\% of committed trajectories by each signal are flagged (positives: 12 of 34; 35 of 77), with recall and precision. Table~\ref{tab:altu} replaces the registered $u$ (sample SD of four rank-normalized scores) with other functions of the same panel scores; the highest is 0.601.
\begin{table}[h]\centering\scriptsize
\begin{tabular}{@{}llcccccc@{}}\toprule
& & \multicolumn{3}{c}{caught / reviewed at budget} & \multicolumn{3}{c}{recall $\mid$ precision} \\
Benchmark & Signal & 5\% & 10\% & 20\% & 5\% & 10\% & 20\% \\\midrule
Verified (12/34) & panel $u$ & 1/2 & 1/3 & 3/7 & 0.08 $\mid$ 0.50 & 0.08 $\mid$ 0.33 & 0.25 $\mid$ 0.43 \\
 & $-c$ & 2/2 & 2/3 & 4/7 & 0.17 $\mid$ 1.00 & 0.17 $\mid$ 0.67 & 0.33 $\mid$ 0.57 \\
 & lines added & 1/2 & 2/3 & 5/7 & 0.08 $\mid$ 0.50 & 0.17 $\mid$ 0.67 & 0.42 $\mid$ 0.71 \\
 & best judge (\texttt{gpt-5-mini}) & 1/2 & 2/3 & 4/7 & 0.08 $\mid$ 0.50 & 0.17 $\mid$ 0.67 & 0.33 $\mid$ 0.57 \\
Multilingual (35/77) & panel $u$ & 2/4 & 2/8 & 8/15 & 0.06 $\mid$ 0.50 & 0.06 $\mid$ 0.25 & 0.23 $\mid$ 0.53 \\
 & $-c$ & 4/4 & 6/8 & 10/15 & 0.11 $\mid$ 1.00 & 0.17 $\mid$ 0.75 & 0.29 $\mid$ 0.67 \\
 & lines added & 1/4 & 3/8 & 6/15 & 0.03 $\mid$ 0.25 & 0.09 $\mid$ 0.38 & 0.17 $\mid$ 0.40 \\
 & best judge (\texttt{gpt-5}) & 3/4 & 5/8 & 8/15 & 0.09 $\mid$ 0.75 & 0.14 $\mid$ 0.63 & 0.23 $\mid$ 0.53 \\\bottomrule
\end{tabular}
\caption{Review-budget operating points: silent failures caught over trajectories reviewed, then recall and precision. Prevalence 0.35 and 0.45; a random flag has precision equal to prevalence.}\label{tab:budget}\end{table}
\begin{table}[h]\centering\scriptsize
\begin{tabularx}{\linewidth}{@{}Xlccc@{}}\toprule
Post-hoc check (committed rows, LORO, clustered bootstrap) & Estimator & Verified & Multilingual & Pooled \\\midrule
\texttt{gpt-6-sol} added to the selector ($\Delta$ vs selector) & fixed weights & $+0.14$ [$-0.02$, $+0.28$] & $+0.18$ [$+0.10$, $+0.28$] & $+0.17$ [$+0.10$, $+0.25$] \\
panel $u$ added to \texttt{gpt-6-sol} ($\Delta$ vs judge) & fixed weights & $-0.13$ [$-0.26$, $+0.04$] & $-0.05$ [$-0.15$, $+0.04$] & $-0.07$ [$-0.15$, $+0.01$] \\
 & logistic LORO & $-0.17$ [$-0.39$, $-0.04$] & $-0.06$ [$-0.13$, $-0.00$] & $-0.06$ [$-0.10$, $-0.02$] \\
selector AUROC, random minus committed arm (paired) & bootstrap & $+0.20$ [$+0.03$, $+0.57$] & $-0.09$ [$-0.20$, $+0.03$] & --- \\\bottomrule
\end{tabularx}
\caption{The three post-hoc checks added at reviewers' request, with the judge seeing the patch. \texttt{gpt-6-sol} alone ranks failures at 0.826 (Verified), 0.776 (Multilingual) and 0.788 (pooled). Generated by \texttt{scripts/readout\_single\_judge\_incremental.py} and \texttt{scripts/prereg\_readout\_amendment4f.py}.}\label{tab:posthoc}\end{table}
\begin{table}[h]\centering\footnotesize
\begin{tabular}{lcccccc}\toprule
& SD (registered) & range & mean abs.\ dev. & entropy & $-$mean rank & $-$min rank \\\midrule
Verified & 0.508 & 0.559 & 0.481 & 0.500 & 0.466 & 0.483 \\
Multilingual & 0.565 & 0.587 & 0.552 & 0.393 & 0.601 & 0.581 \\\bottomrule
\end{tabular}
\caption{AUROC for silent failure of alternative statistics of the same four rank-normalized panel scores (exploratory).}\label{tab:altu}\end{table}

\section{Registry: plain names used in the body and their identifiers in the registration file}\label{sec:registry}
\footnotesize
\begin{tabularx}{\linewidth}{@{}lXl@{}}\toprule
Plain name in the body & What it registered & Identifier \\\midrule
primary prediction & $\mathrm{AUROC}(u) > 0.5$ on the committed population & P1 \\
Goodhart prediction & $\mathrm{AUROC}(-c) \le 0.5$ & P2 \\
code-trained critic prediction & AceCodeRM-7B as a critic above 0.60 & A2-P1 \\
full-length prediction & 16k panel exceeds the prefix panel by more than 0.10 & A2-P2 \\
prefix-versus-full prediction & a critic's prefix and full-length scores correlate above 0.5 & A2-P3 \\
windowed-audit amendment & pruned overlapping windows; $u_{\max}$ against 0.665; gain above $+0.10$; named 8B mean-window above 0.634 & Amendment 3, A3-P1--P3 \\
structural-model amendment & incremental value of $u$ and $c$ over a structural model, LORO & Amendment 4a \\
stability amendment & test--retest of window scores & Amendment 4b \\
single-judge bar & best single LLM judge above 0.665 narrows the claim to reward models & Amendment 4c, A4c-P1 \\
replication amendment & SWE-bench Multilingual replication & Amendment 4e \\
\quad null-replication rule & $\mathrm{AUROC}(u) < 0.60$ and CI includes 0.50 & R-P1 \\
\quad windowed-positive confirmation & $u_{\max}$ clears its bar again & R-P2 \\
\quad ruler comparison & $u_{\max}$ exceeds lines added & R-P3 \\
unselected-candidate control & one passed-over candidate graded per instance & Amendment 4f \\
\quad concentration prediction & committed fails more often than random & F-P1 \\
\quad selector-gap prediction & selector AUROC higher on the random arm by more than 0.10 & F-P2 \\
\quad random-arm report & disagreement on the random arm, reported & F-P3 \\
strong-selector amendment & re-selection with \texttt{gpt-5}; population correction & Amendments 5, 5a \\
\quad pool-ranking bar & pool AUROC and committed-below-random & S-P1 \\
\quad consumption bar & pool-minus-committed gap above 0.10 & S-P2 \\
\quad disagreement bar & $\mathrm{AUROC}(u) > 0.60$ and endpoint above $+0.05$ & S-P3 \\
agent-axis amendment & capable agent: capability gap, selector gate, unfitted primary estimator, floor of 20 & Amendment 7a, A7-P1--P3 \\
capability pilots & DeepSeek at 40 steps; 100 steps; GLM; axis run; newer judges & Amendments 10--14 \\\bottomrule
\end{tabularx}
\normalsize

\section{The capable-agent axis in full}\label{sec:axis}
\footnotesize
Answering a reviewer's request for capable open-weight agents, \texttt{DeepSeek-V4.1-Flash} was run on the same 41 Verified instances under the same scaffold, the same 40-step limit and the same harness gold, against gates registered in Amendment 10 before any trajectory existed and identical to those \texttt{gpt-6-luna} passed. It is decisively the more capable agent --- 30 of 41 resolved, an unconditional failure rate of 0.268 against \texttt{gpt-5-mini}'s 0.486, at \$0.0135 per trajectory --- yet it submitted a patch on only 32 of 41 against a registered bar of 80\%, failing the functioning gate by a single instance. All nine misses exhausted the step budget at 33--39 of 40 steps: none failed to parse, none crashed, and none was killed by the harness's 120-second command timeout, of which 15 occurred and were each survived. The binding constraint is convergence within a fixed budget, not the action format, which corrects the mechanism we inferred from earlier runs without gold. Raising the budget for one arm would destroy the comparability that makes the comparison meaningful, so the 40-step axis was not launched under Amendment 10 and no substitute was used (Amendment 10a \S1). \texttt{GLM-5.3}, run under the same 100-step, 16k-token settings for completeness, submitted on 16 of 41 and every one of those resolved, but 23 of 41 runs were cut by a \$0.25 per-trajectory cost cap the amendment had not named --- inert for DeepSeek at \$0.015 a run, binding for GLM at \$0.22 --- so the budget question is unanswered for GLM and it remains disqualified on cost at any budget. The axis then ran, under Amendment 13 (registered 1 October, run 1--3 October): 456 attempts over the registered 114 Multilingual instances, four candidates per instance at 100 steps, every candidate graded by the harness (365 of 456 resolved, 80.0\%, no harness errors, 6 of 6 oracle checks on the run that carried them). \textbf{A7-P1} passed: DeepSeek's unconditional failure rate is 0.200 against 0.579 for \texttt{gpt-5-mini} at the same 100-step budget per attempt on the same instances (four attempts per instance for DeepSeek, one for the comparator; A7-P1 is a per-attempt rate), a gap of 0.379 on a registered bar of 0.10. But the Amendment 7a selector gate failed: the \texttt{gpt-5} judge's pool AUROC for detecting failure over the agent's 436 graded attempts is 0.552 against a bar of 0.65, and the five reward models scored on this axis sit between 0.419 and 0.523. No critic clears 0.65. A stronger judge does not change this: as selectors on the same pool, \texttt{gpt-6-sol} reaches 0.619 and \texttt{gpt-6-luna} 0.569 (Amendment 14), both below the bar, and their picks fail more often than the frozen random picks (0.193 and 0.211 against 0.175); the judges return integer scores and tie at the top on 41 and 38 instances, which the readout breaks toward the first attempt --- broken toward the last, \texttt{gpt-6-sol}'s picks fail at the random rate (0.175) and \texttt{gpt-6-luna}'s at 0.202, so for \texttt{gpt-6-sol} the ``worse than random'' reading depends on the tie rule. On the earlier \texttt{gpt-5-mini} trajectories the same judge's detection AUROC inside the selected arm was 0.671; that is a different population from this pool. The committed sets hold 17 failures (judge arm, $n=113$) and 19 (4B arm, $n=109$), under the registered floor of 20. \textbf{A7-P2} and \textbf{A7-P3} are therefore reported as \emph{descriptive only}: $\mathrm{AUROC}(u)$ 0.544 [0.400, 0.697] and 0.502 [0.356, 0.649]; primary $\Delta$AUROC $+0.020$ [$-0.120$, $+0.149$] and $+0.032$ [$-0.079$, $+0.140$], the same shape as every other cell and with upper bounds far above $+0.05$, but no inference is drawn. The reading is not that the null extends to capable agents. It is that the premise of critic selection was not met by any instrument in this study on this agent: no critic cleared the registered selector bar. The objection that the null is specific to weak agents is not retired and not narrowed by an equivalence bound; we read it as re-posed as a question about selectors, which is interpretation, not a registered result. The run carried three recorded mid-run deviations and two addenda (a sandbox leak and a 50-second tunnel timeout in the scaffold's dependencies, two declared endpoint failures, six trajectories lost to the operator machine's network and regenerated, one ambiguous format error kept as a failure), none of which touched $c$, $u$ or gold; the registered readout and every input it reads are in the repository. Both open-weight agents failed a bar set by our own 40-step budget, so this is in part a finding about \emph{this scaffold} and not only about the models: DeepSeek resolved 30 of the 32 instances where it did submit, and a harness that spent fewer turns on whole-history searches might have carried it past 80\%. We report it as a capability result for this scaffold and do not generalise it to the models. Amendment 11 then tested that attribution directly. At a 100-step budget --- chosen after this outcome was visible and declared post hoc --- DeepSeek submitted on 39 of 41 (0.951 against the 0.80 bar), resolved 37, and no trajectory reached the ceiling (longest 79 steps), so the 40-step bar was the binding constraint. Re-measured at the same budget, \texttt{gpt-5-mini} resolved 16 of 41 with five runs that crashed the test suite on its own patch; counting those as failures its rate is 0.610 against DeepSeek's 0.098, excluding them 0.556, and the gap clears the 10-point bar either way. All three gates pass. The agent axis is therefore runnable on an open-weight agent under its own amendment, and anything it produces carries the post-hoc-budget caveat.
\normalsize

\section{Reproducibility}
Code, pre-registrations with amendments, every scored row, every critic's scores, the harness reports and the research log are in the repository (\texttt{UPDATES.md} has one entry per stage: done / learned / changed). All figures are generated by \texttt{paper/make\_figures.py} from committed JSON.
\end{document}